\ifdefined\TwoColumns
\documentclass[10pt,journal,twocolumn]{IEEEtran}
\else
\documentclass[12pt,journal,onecolumn]{IEEEtran}
\fi
\ifCLASSOPTIONtwocolumn
\newcommand{\colwrap}{\\}
\newcommand{\colspace}{\\}
\else
\newcommand{\colwrap}{}
\newcommand{\colspace}{\quad}
\fi
\usepackage[T1]{fontenc}
\usepackage{amsmath,amssymb,amsthm}
\usepackage{microtype,booktabs,array,graphicx,xcolor,pgfplots}
\pgfplotsset{compat=1.18}
\definecolor{ink}{HTML}{142A42}
\definecolor{sea}{HTML}{006B6A}
\definecolor{slate}{HTML}{475D71}
\definecolor{faint}{HTML}{B7C8CE}
\definecolor{rust}{HTML}{AB4726}
\usepackage[unicode,colorlinks=true,linkcolor=sea,citecolor=sea,urlcolor=sea,
pdftitle={Prediction After Storage and the Cost of Maintaining a Record},
pdfsubject={A Mathematical Theory of Information and Computation},
pdfauthor={Peng Wang},pdfdisplaydoctitle=true,bookmarksnumbered=true]{hyperref}
\ifdefined\pdfinfoomitdate\pdfinfoomitdate=1\fi
\ifdefined\pdftrailerid\pdftrailerid{}\fi
\ifdefined\pdfgentounicode\input glyphtounicode\pdfgentounicode=1\fi
\newtheoremstyle{formal}{\topsep}{\topsep}{\itshape}{}{\bfseries\color{ink}}{.}{.45em}{}
\theoremstyle{formal}
\newtheorem{theorem}{Theorem}
\newtheorem{extension}{Theorem}

\newtheorem{proposition}{Proposition}
\newtheorem{lemma}{Lemma}
\newtheorem{corollary}{Corollary}

\newcommand{\E}{\mathbb{E}}
\newcommand{\R}{\mathbb{R}}
\newcommand{\F}{\mathbb{F}_2}
\newcommand{\X}{\mathcal{X}}
\newcommand{\Q}{\mathcal{Q}}
\newcommand{\A}{\mathcal{A}}
\newcommand{\V}{\mathcal{V}}
\newcommand{\C}{\mathcal{C}}
\newcommand{\U}{U_{\mathrm{full}}}
\newcommand{\UK}{U^*_{\mathrm{lab}}(K)}
\newcommand{\KL}{D_{\mathrm{KL},2}}
\newcommand{\bone}{\mathbf{1}}
\newcommand{\norm}[1]{\lVert #1\rVert}

\newcommand{\ip}[2]{\langle #1,#2\rangle}
\newcommand{\ind}{\mathrel{\perp\!\!\!\perp}}
\newcommand{\dd}{\,\mathrm{d}}

\DeclareMathOperator{\rank}{rank}
\DeclareMathOperator{\Span}{span}
\DeclareMathOperator{\supp}{supp}
\DeclareMathOperator{\Tr}{tr}

\newcommand{\TV}{\mathrm{TV}}
\newcommand{\Pn}{P_{1:n}}
\newcommand{\Ent}{\mathcal H}

\newcommand{\nd}{\mathcal D}
\newcommand{\notehead}[1]{\noindent\textbf{\color{ink}#1}\enspace}
\title{Prediction After Storage and the Cost\\of Maintaining a Record}
\author{Peng Wang}
\begin{document}
\markboth{A Mathematical Theory of Information and Computation}{Peng Wang \quad Prediction After Storage}
\maketitle
\begin{abstract}
A record is written before the question it must answer is known.
We measure its value by the reduction in expected logarithmic loss.
A common subspace for all adaptive transcripts bounds this value and
gives an access threshold for stationary families of product questions.
We then ask how many stored bits must change when a uniformly
chosen input bit flips. For uniform nonzero parities of $Bk$ fair
bits, allow one adaptive bit read in each of $B$ banks of $2^k-1$
bits. At fixed mean gain $0<u<1$, as $B\to\infty$ and
$k=o(\sqrt B)$, a fixed Boolean record costs
$\Theta_u(2^k/k)$ more changes per update than an independent
public choice of record. In a high-gain regime this difference
has order $2^k e\ln(1/e)/k$ for allowed loss $e=1-u$.
The converse combines a spectral estimate with the cost of leaving
a set of poorly predicted inputs. Comparing the addresses used by
accurate predictors with uniform addresses controls the contribution
of low-gain records in a mixture. We also give a construction at
linear word lengths and identify exactly when a public choice can
improve on the mixture of complete and constant records.
\end{abstract}

\section{Introduction}
A machine stores four independent fair bits. A question asks for
the parity of a uniformly chosen nonempty subset. Two reads before
the question give at most $3/15$ bits of expected gain. With two
reads after the question the optimum is $10/15$. Storing the total
parity as a fifth bit raises it to one. Every triple is the total
parity combined with the omitted bit. The fifth bit adds no
information about the input beyond the other four, yet it changes
the cost of using them. A flip now also changes the fifth bit.

Which predictions can a limited reader recover, and how much
must change to preserve them? An independent choice cannot beat
its best realization at fixed hard budgets. A mean constraint
allows a lottery over expensive and cheap records. We quantify
the cost of using a single record instead.

\subsection{Main results}
Sections~\ref{sec:model}--\ref{sec:dim} give the statistical
model and a common space for adaptive reads.
With full access to a high-rate label, pairs and squares of
the cube are optimal under the noise laws in
Sections~\ref{sec:pairs}--\ref{sec:square}.
Sections~\ref{sec:law}--\ref{sec:cont} give a stationary
threshold for product questions and a quantization bound.
The threshold concerns a fraction of a possibly vanishing gain.

For maintenance go from Sections~\ref{sec:updates}--\ref{sec:banks}
to Section~\ref{sec:newmodel}. Each slot may depend on all $Bk$
inputs. A public map is chosen independently and held fixed
across updates. Normalize cost by $2^{k-1}$, the cost of the
complete tables.

\begin{center}\small
\begin{tabular*}{\linewidth}{@{\extracolsep{\fill}}lll@{}}
\toprule
Record class & Normalized minimum & Result\\
\midrule
Fixed affine & $1-o(1)$ & Theorem~\ref{thm:affscale}\\
Fixed Boolean & $u+\Theta_u(1/k)$ & Theorem~\ref{thm:scale}\\
Public affine & $u$ & Theorem~\ref{thm:affuniform}\\
Public Boolean & $u+o(1/k)$ & Theorem~\ref{thm:scale}\\
\bottomrule
\end{tabular*}
\end{center}
Here $0<u<1$ is fixed, $B\to\infty$ and $k=o(\sqrt B)$.
The exact affine public result holds for all $B\ge256$.
For $k\ge2$ the last row lies strictly below $u$ even at
finite sizes. The scaling can change for longer words.
Take $k=B^2$ and $u=0.99$. The normalized fixed cost exceeds
$u$ by $\Theta(B^{-2})$ by Theorem~\ref{thm:smallloss},
while the public cost falls below $u$ by at least order
$B^{-1}$ by Proposition~\ref{prop:half}.

\subsection{Statistical and computational comparisons}
Grouping observations by predictive law is related to
predictive equivalence~\cite{shalizi}. The information
bottleneck~\cite{ib} trades compression against relevance.
With complete access and independent $Q$, our gain
$I(R;Y_Q\mid Q)=I(R;(Q,Y_Q))$ is the information-distilling
quantizer objective~\cite{distill}. Logarithmic loss~\cite{jiao}
gives the same unit under partial access. Usable and decodable
information~\cite{xu,dubois} limit predictors. We restrict their
input and sometimes their computation. Huleihel and
Ordentlich~\cite[Theorem~1]{huleihel} measure information about
a whole vector. A bit of a fair independent pair and its parity
each convey one bit about the pair, but only the latter answers
a parity question.

Local source coding~\cite{local} restricts the portion of an
encoded file used in reconstruction. Query-dependent reading
also appears in minimax inner-product estimation~\cite{reading}.
A different model allows retrieval from an archive after an
initial representation is stored~\cite{archive}. Here all
observation-dependent persistent state is charged. We use
standard decision-tree expansions~\cite{decision}, Fourier
analysis on the Boolean cube~\cite{fourier}, conditional expectation
spectra~\cite{calmon} and entropy bounds related to squared
error~\cite{ordentlich}.

The operational objective follows the converse and construction
approach of Shannon~\cite{shannon}. The bank layout is closely
related to functional retrieval from arrays. In particular,
the equal-column counting principle and the divisible direct
construction appear in Nassar and Yaakobi~\cite[Theorem~16(a,c)]{arraycodes}.
Error-correcting data structures~\cite{wolf} and the cost of
quantized linear computation~\cite{access} give other access
models. We use a noiseless record, permit prediction error under
a question law and charge physical changes to an already chosen
representation. This combination makes the cost comparison
sensitive to the order of quantifiers over the seed and the input.

\subsection{Which update bounds can be compared?}
A dynamic cell-probe algorithm can store history-dependent state.
P\v{a}tra\c{s}cu and Demaine~\cite[pp.~940--941]{patrascu}
account for information transferred between intervals of operations.
Larsen~\cite[Sections~2--3]{larsen} combines an epoch decomposition
with a sampling argument for dynamic range counting. Our state depends only on the current
input and the installed map. Materializing that state in cells
of $w$ fixed slots requires at least $C/w$ mean writes for $C$
mean changes. This need not count the reads to locate the cells.
Conversely many probes along a history need not imply many
physical changes on one edge.

Vatedka and Tchamkerten~\cite[Theorem~III.2]{localupdate} study
local recovery and updates of source fragments under an average
criterion. Vatedka, Chandar and Tchamkerten~\cite[Theorems~II.1
and II.2]{worstupdate} treat worst-case locality and impose explicit
hypotheses in the converse. Chandran, Kanukurthi and Ostrovsky%
~\cite{luldc} consider corruption
under a prefix Hamming metric. The present comparison concerns
uniformly chosen linear functionals, single-coordinate flips
and a mean loss. It requires neither recovery from corruption nor
a compression rate near source entropy. Our construction retains the raw bits.

\notehead{Relation to linearity testing.}
A natural approach to parity prediction would be to identify
a character close to each product of stored signs. In the
tradition of Blum, Luby and Rubinfeld~\cite{blr}, the affine
four-point test~\cite[Section~2.2]{fourtest} gives
\[
 \E_{x,y,z} f(x)f(y)f(z)f(x+y+z)
       =\sum_a\widehat f(a)^4=\|f\|_{U^2}^4
\]
for a sign function $f$ and independent uniform inputs.
A large average forces a large coefficient by Parseval.
Predictive gain alone supplies no such test value for every
address tuple. Section~\ref{sec:medium} compares probability
laws on tuples and only asks for good correlations on a
subset of inputs. It needs no consistent labeling of all tuples.

\section{The statistical experiment}\label{sec:model}
All random variables have finite alphabets unless stated otherwise. Logarithms are base two, and $\ln$ denotes the natural logarithm. Restrict $\X$ to the support of the observation $X$. Let $W$ denote the state and $Y_q$ the answer to query $q$ in a finite set $\Q$. Assume that $(Y_q)_{q\in\Q}$ and $X$ are conditionally independent given $W$. Let $Q$ be independent of the state, observation and answer vector, with $\Pr(Q=q)=w_q$. Zero-weight questions may be discarded whenever we discuss sufficiency.

An encoder observes $X$ and writes $R$ without knowing $Q$. On question $q$ a reader produces a transcript $V_q$ from $R$. A decoder outputs a probability vector $h_q(V_q)$ on the answer alphabet. In a deterministic scheme the fixed-query chain is
\[
Y_q\; -\; W\; -\; X\; -\; R\; -\; V_q.
\]
All observation-dependent persistent state belongs to $R$. Code, task weights and the experiment law may be chosen in advance. Different cost conventions will be stated explicitly.

\subsection{Randomness and logarithmic loss}
Use hard budgets on each run in the access problem. In Section~\ref{sec:newmodel} we add a separate mean cost constraint and average over a public seed. Any independent random tapes used by the encoder, reader and decoder can be sampled jointly before the experiment. Conditional on the tapes, the induced scheme is deterministic and obeys the same budgets. Its risk, evaluated at the predictions it actually outputs, averages to the randomized risk. Optimizing its decoder for each fixed tape can only decrease this risk. Thus lower bounds on deterministic risk apply to randomized schemes, and a mixture cannot beat the best deterministic scheme under these same per-run budgets. This argument concerns expected loss on realized predictions. It does not give free access to averages of many computationally restricted outputs.

Write $p_q(x)=\Pr(Y_q=\cdot\mid X=x)$ and $p_q^V=\Pr(Y_q=\cdot\mid V_q)$. With $0\log 0=0$ and infinite loss for assigning zero probability to a realized outcome of positive probability, conditioning gives
\begin{equation}\label{eq:score}
 \E[-\log h_q(V_q)_{Y_q}]
 =H(Y_q\mid V_q)+\E\,\KL(p_q^V\Vert h_q(V_q)).
\end{equation}
Indeed, subtracting the conditional entropy leaves the sum of $p_y\log(p_y/h_y)$ over outcomes at each transcript. Applying $\ln u\le u-1$ to $u=h_y/p_y$ on the support of $p$ proves nonnegativity, with equality only for identical laws. An unrestricted decoder therefore attains the posterior risk. Its gain relative to predicting the prior is
\begin{equation}\label{eq:gain}
 U=\sum_q w_q I(Y_q;V_q)=I(Y_Q;V_Q\mid Q).
\end{equation}
For every fixed query the Markov chain gives the exact identity
\begin{align}\label{eq:decomp}
 H(Y_q\mid V_q)
 &=H(Y_q\mid W)+I(Y_q;W\mid X)\notag\\
 &\quad+I(Y_q;X\mid R)+I(Y_q;R\mid V_q).
\end{align}
For example $I(Y_q;X\mid R)=H(Y_q\mid R)-H(Y_q\mid X)$ because $Y_q\ind R\mid X$. The other two differences telescope in the same way. Equations~\eqref{eq:score} and~\eqref{eq:decomp} isolate observation, storage, access and prediction errors.

\begin{proposition}[Exact posterior preservation]\label{prop:suff}
For the profile $S(x)=(p_q(x))_{q:w_q>0}$, complete readout of a fixed record matches the risk from $X$ exactly when $S(X)$ is a function of the record. It then satisfies
\[
 H(R)\ge H(S(X)),\qquad
 s\ge \left\lceil\log |\supp S(X)|\right\rceil
\]
when represented by $s$ bits. Both bounds are attained by labeling the distinct profiles.
\end{proposition}
\begin{proof}
The excess loss equals $\sum_q w_q I(Y_q;X\mid R)$, a sum of nonnegative terms. It vanishes exactly when every posterior of positive query weight is constant on each nonempty record cell. This is precisely the stated factorization. A function cannot increase entropy or support size. The profile label has exactly the required support, and a fixed-length index encodes it.
\end{proof}

\subsection{Permitted reads}
Let $[s]=\{1,\ldots,s\}$. A nonempty family $\A\subseteq 2^{[s]}$ is downward closed if $B\subseteq A\in\A$ implies $B\in\A$. In the query-first experiment, each $q$ chooses a finite decision tree on the bits of $R\in\{0,1\}^s$. An address can depend on prior values. The set of distinct addresses on each realized path must lie in $\A$. Repeated reads can be deleted, since their values are known. The transcript identifies the terminal leaf. In the read-first experiment, one tree is used before learning $q$, and the decoder still knows $q$. Define
\begin{equation}\label{eq:dim}
\begin{gathered} d=|\A|-1,\qquad
 \A_t=\{A\subseteq[s]:|A|\le t\},\colspace{}
 d(s,t)=\sum_{j=1}^{\min(s,t)}\binom{s}{j}.\end{gathered}
\end{equation}
We always name which protocol is being optimized. For complete readout with an arbitrary alphabet of at most $K$ labels, write $\UK$ for the optimum. We reserve $\U$ for the gain from $X$ itself. Finiteness of the encoders and reduced trees ensures attainment after optimizing the decoder.

\section{A dimension bound for adaptive reads}\label{sec:dim}
For this section $Y_q\in\{-1,1\}$ is balanced for each $q$. The real Hilbert space $L^2(P_X)$ has inner product $\ip{f}{g}=\E[f(X)g(X)]$. Let $P_{\V}$ be the orthogonal projection onto a subspace $\V$. Define
\[
\begin{gathered} g_q(x)=\E[Y_q\mid X=x],\quad a_q=\norm{g_q}_{\infty},\colspace{}
 \psi(u)=1-h_2((1+u)/2),\quad -1\le u\le1,\end{gathered}
\]
where $h_2(p)=-p\log p-(1-p)\log(1-p)$. The balanced assumption makes $g_q$ centered. It also makes the no-observation loss exactly one bit.

\begingroup
\setlength{\abovedisplayskip}{6pt}\setlength{\belowdisplayskip}{6pt}
\setlength{\abovedisplayshortskip}{3pt}\setlength{\belowdisplayshortskip}{4pt}
\begin{lemma}[Entropy and a conditional mean]\label{lem:psi}
For $|u|\le1$,
\begin{equation}\label{eq:series}
 \psi(u)=\sum_{j\ge1}c_j u^{2j},\quad
 c_j=\frac{1}{(\ln 2)\,2j(2j-1)},\quad \sum_{j\ge1}c_j=1.
\end{equation}
The function $v\mapsto\psi(\sqrt v)$ is convex on $[0,1]$. For $|a|,|u|\le1$,
$\psi(au)\le\psi(a)u^2$. When $a\ne0$, equality holds precisely for $u\in\{-1,0,1\}$. Moreover,
\[
 I(Y_q;V_q)=\E\psi\big(\E[g_q(X)\mid V_q]\big).
\]
\end{lemma}
\begin{proof}
For $|u|<1$, differentiating gives $\psi'(u)=\ln((1+u)/(1-u))/(2\ln 2)$. Integrating the power series for this derivative from zero proves~\eqref{eq:series} on the open interval. Monotone convergence as $u\uparrow1$ and evenness give the endpoints. Each power $v^j$ is convex on $[0,1]$. The bound follows from $u^{2j}\le u^2$, strictly for $j=2$ when $0<|u|<1$. Finally the posterior probability of $+1$ is $(1+\E[g_q(X)\mid V_q])/2$ by the Markov property and iterated expectation. Substitute it into $1-H(Y_q\mid V_q)$.
\end{proof}

\begin{lemma}[A common space for all questions]\label{lem:tree}
For a fixed deterministic record, every centered function of any allowed transcript lies in the same subspace
\[
 \V=\Span\{R_A-\E R_A:\ \varnothing\ne A\in\A\},
 \qquad R_A=\prod_{i\in A}R_i.
\]
In particular $\dim\V\le d$, even if the trees differ between queries.
\end{lemma}
\begin{proof}
For a leaf reached with bits $b_i$ at addresses $i\in A$, its indicator on the support of $X$ is
$\prod_{i\in A:b_i=1}R_i\prod_{i\in A:b_i=0}(1-R_i)$. The deterministic path fixes every address, so matching its bits is sufficient to reach that leaf. Expansion gives a linear combination of monomials indexed by subsets of $A$. The constant disappears upon centering. Downward closure puts every surviving term in $\V$. A transcript function is a linear combination of leaf indicators.
\end{proof}

\begin{proposition}[Spectral bound]\label{prop:spec}
Put $f_q=\sqrt{w_q\psi(a_q)}\,g_q/a_q$ for $a_q>0$ and $f_q=0$ otherwise. Form $G=(\ip{f_i}{f_j})_{i,j\in\Q}$. Denote its eigenvalues in decreasing order by $\lambda_i$, padded with zeros. For a fixed deterministic encoder and reader,
\begin{equation}\label{eq:spectral}
 U\le\sum_q\norm{P_{\V}f_q}_2^2\le\sum_{i=1}^{d}\lambda_i.
\end{equation}
The final upper bound on $U$ also holds for randomized schemes.
\end{proposition}
\begin{proof}
The conditional expectation of $g_q$ given $V_q$ is its orthogonal projection onto the space of transcript functions, since its residual has zero inner product with each such function. This projection is centered. By Lemma~\ref{lem:tree}, its norm is bounded by $\norm{P_\V g_q}_2$. Its absolute value is at most $a_q$. Apply Lemma~\ref{lem:psi} to the conditional mean divided by $a_q$. If $a_q=0$ the gain vanishes.

Let $F$ map the $q$th standard vector to $f_q$. The nonzero eigenvalues of $FF^*$ and $F^*F=G$ agree, as $F$ and $F^*$ identify corresponding positive eigenspaces up to a scalar. In an orthonormal eigenbasis $u_i$ of $FF^*$ the projected energy is
\[
 \Tr(P_\V FF^*)=\sum_i\lambda_i\norm{P_\V u_i}_2^2 .
\]
The coefficients lie in $[0,1]$ and sum to $\dim\V\le d$. Moving their mass to the largest eigenvalues gives the claimed bound. The final expression is independent of the encoder and reader, so conditioning on random tapes gives the same inequality.
\end{proof}

\endgroup
\section{Noisy parity queries}\label{sec:walsh}
Let $n\ge1$, $M=2^n$, $N=M-1$ and $W$ be uniform on $\F^n$. Write $X=W\oplus Z$ with $Z\ind W$. The coordinates of $Z$ may be dependent. For $a\in\F^n\setminus\{0\}$ let
\begin{equation}\label{eq:model}
\begin{gathered} \chi_a(x)=(-1)^{a\cdot x},\quad Y_a=\chi_a(W),\colspace{}
 \eta_a=\E\chi_a(Z),\quad v_a=w_a\psi(\eta_a).\end{gathered}
\end{equation}
Here the dot product is over $\F$, the weights are nonnegative and $\sum_{a\ne0}w_a=1$. For any $x,z$, $\Pr(X=x,Z=z)=M^{-1}\Pr(Z=z)$. Thus $X$ is uniform and independent of $Z$, and $g_a(x)=\eta_a\chi_a(x)$. A nonzero character has zero average by pairing points that differ in an active coordinate. Since $\chi_a\chi_b=\chi_{a\oplus b}$, the characters are orthonormal. In particular $\U=\sum_{a\ne0}v_a$.

\begin{theorem}[Arbitrary query weights and read families]\label{thm:access}
Assume $0\le s\le n$ and let $U^*(\A)$ be the optimum with the query known before reading. If $v_{(1)}\ge\cdots\ge v_{(N)}$ are the sorted values, then
\begin{equation}\label{eq:bracket}
 \frac{d}{N}\sum_{a\ne0}v_a\ \le\ U^*(\A)\ \le\ \sum_{i=1}^{d}v_{(i)} .
\end{equation}
\end{theorem}
\begin{proof}
Orthogonality makes the Gram matrix in Proposition~\ref{prop:spec} diagonal with entries $v_a$. For the lower bound draw an ordered basis $(b_1,\ldots,b_n)$ of $\F^n$ uniformly. Write $R_i=b_i\cdot X$ for $1\le i\le s$. Every nonempty $A\in\A$ realizes the question $a_A=\bigoplus_{i\in A}b_i$ by reading exactly $A$. The values $a_A$ are nonzero and distinct by independence of the basis. Their observed parities determine their full posteriors, since $g_{a_A}(X)=\eta_{a_A}\chi_{a_A}(X)$.

The group of invertible linear maps acts transitively on the nonzero vectors and preserves the uniform basis law. Each fixed question therefore has coverage probability $d/N$. Guessing the prior on all other queries gives expected gain $(d/N)\sum_a v_a$. Some deterministic basis attains at least this mean.
\end{proof}

\subsection{A correction for independent questions}
The dimension bound can give credit for more independent bits than fit in the record. Let $a_1,\ldots,a_N$ be the sorted query vectors, $v_{(N+1)}=0$ and $r_k=\rank_{\F}(a_1,\ldots,a_k)$. For $r\ge1$ define
\[
 u_s(r)=\psi^{-1}(\min\{1,s/r\}),\qquad
 \Delta_s(r)=r\big(1-u_s(r)^2\big).
\]
The inverse is on $[0,1]$, where $\psi$ is continuous and strictly increasing from zero to one.

\begin{theorem}[Rank correction for sorted prefixes]\label{thm:rank}
Under the hypotheses of Theorem~\ref{thm:access},
\begin{equation}\label{eq:rank}
 U^*(\A)\le
 \sum_{k=1}^{N}\big(v_{(k)}-v_{(k+1)}\big)
 \min\{d,\ k-\Delta_s(r_k)\}.
\end{equation}
Any ordering within ties gives the same bound.
\end{theorem}
\begin{proof}
Put $e_i=\norm{P_\V\chi_{a_i}}_2^2$. By orthonormality, $e_i\le1$ and $\sum_i e_i\le d$. The first inequality in~\eqref{eq:spectral} yields $U\le\sum_i v_{(i)}e_i$. Fix $k$ and choose $r=r_k$ independent query vectors in the prefix. Their observed signs $B_1,\ldots,B_r$ are independent and fair, because the corresponding linear map has $2^{n-r}$ preimages per output.

Let $m_j=\E[B_j\mid R]$. Since every member of $\V$ is a function of $R$, each selected $e_i$ is at most the corresponding $\E m_j^2$. Conditional entropy is subadditive. Independence of the $B_j$ and Lemma~\ref{lem:psi} give
\begin{align*}
 s&\ge H(R)\ge I((B_1,\ldots,B_r);R)\\
  &\ge \sum_{j=1}^{r} I(B_j;R)
   =\sum_{j=1}^{r}\E\psi(m_j)
   \ge r\psi\left(\sqrt{\frac1r\sum_{j=1}^{r}\E m_j^2}\right).
\end{align*}
The last step is Jensen's inequality for $v\mapsto\psi(\sqrt v)$ over both $j$ and $R$. Inverting and using $|m_j|\le1$ bounds the selected sum by $r u_s(r)^2$. The other $k-r$ contributions are at most one each. Hence $\sum_{i\le k}e_i\le\min\{d,k-\Delta_s(r_k)\}$. Expanding $v_{(i)}=\sum_{k=i}^N(v_{(k)}-v_{(k+1)})$ proves~\eqref{eq:rank}. Only complete tie groups have nonzero coefficients.
\end{proof}

\noindent\textbf{Why the Gram matrix alone is insufficient.}
Take independent fair signs $A,B,C$. The equally weighted triples $(A,B,AB)$ and $(A,B,C)$ have identical Gram matrix $I_3/3$. With two fully readable bits the first triple has optimal gain one. For the second, independence gives $\sum_j I(B_j;R)\le H(R)\le2$ with $(B_1,B_2,B_3)=(A,B,C)$. Storing two of them attains the resulting $2/3$ bound.

\begingroup
\setlength{\abovedisplayskip}{6pt}\setlength{\belowdisplayskip}{5pt}
\setlength{\abovedisplayshortskip}{3pt}\setlength{\belowdisplayshortskip}{4pt}
\subsection{Timing of the query}
\begin{corollary}[Exact separation]\label{cor:timing}
Suppose $Z=0$, $w_a=1/N$ and $0\le t\le s\le n$. The optimal gains with at most $t$ reads are
\begin{equation}\label{eq:timing}
 U^*_{\mathrm{query\ first}}=\frac{\sum_{j=1}^{t}\binom{s}{j}}{2^n-1},
 \qquad
 U^*_{\mathrm{read\ first}}=\frac{2^t-1}{2^n-1}.
\end{equation}
\end{corollary}
\begin{proof}
The equal weights make the bounds in~\eqref{eq:bracket} coincide. In the reverse order one transcript with at most $2^t$ leaves is common to all questions. Its centered functions have dimension at most $2^t-1$. Apply the argument of Proposition~\ref{prop:spec} with this smaller space. Storing the first $s$ coordinates and reading a fixed $t$ of them answers all $2^t-1$ supported nonempty parities. Every other parity includes an independent unread bit and is conditionally fair.
\end{proof}

For even $s=n$ and $t=n/2$, the query-first gain tends to $1/2$ by binomial symmetry and $2^{-n}\binom n{n/2}\to0$. The read-first gain is $1/(2^{n/2}+1)$. At $n=64$ the gains are approximately $0.549673$ and $2.3283\times10^{-10}$. The assumption $s\le n$ is essential to the basis argument. The fifth bit in the introduction permits a triple parity to be recovered from the total parity and the omitted bit.

\section{A uniform noise estimate}\label{sec:noise}
Suppose the questions are uniform and the noise coordinates are independent Bernoulli variables with common parameter $p\in[0,1/2]$. Write $\rho=1-2p$, $\alpha=d/N$ and $|a|$ for Hamming weight. Then $\eta_a=\rho^{|a|}$.

\begin{theorem}[Finite-size approximation]\label{thm:noise}
For every downward-closed $\A$ with $s\le n$,
\begin{equation}\label{eq:noise}
 \left|U^*(\A)-\alpha\,\psi(\rho^{n/2})\right|
 \le\sqrt{\frac{\alpha}{n(1-2^{-n})}} .
\end{equation}
\end{theorem}
\begin{proof}
Let $J$ be the weight of a uniformly drawn nonzero vector. This is a $\mathrm{Bin}(n,1/2)$ variable conditioned to be positive. For $0\le x\le1$ and $v>0$,
$|x^v-x|\le |v-1|$. For $v\ge1$ use $x^v\ge1+v(x-1)$ and $x^v\le x$, and for $v\le1$ reverse both inequalities. With $x=\rho^{nj}$ and $v=2J/n$, the series in~\eqref{eq:series} gives
\[
 \left|\psi(\rho^J)-\psi(\rho^{n/2})\right|\le |2J/n-1|.
\]
Write $D=\psi(\rho^J)-\psi(\rho^{n/2})$. Before conditioning, $2J/n-1$ has second moment $4(n/4)/n^2=1/n$. Thus $\E D^2\le 1/[n(1-2^{-n})]$. If $B$ is the indicator of the best $d$ queries, the bounds in~\eqref{eq:bracket} differ from $\alpha\psi(\rho^{n/2})$ by $\E[BD]$ and $\alpha\E D$. Both are bounded in magnitude by $\sqrt{\alpha\E D^2}$ by Cauchy--Schwarz.
\end{proof}

\endgroup
\begin{corollary}[Central window and complete storage]\label{cor:clt}
For $s=n-b$ with fixed nonnegative integer $b$, if $(2t-s)/\sqrt{s}\to z\in\R$ and $np\to c<\infty$, then
\begin{equation}\label{eq:clt}
 U^*(\A_t)\longrightarrow 2^{-b}\Phi(z)\psi(e^{-c}),
\end{equation}
where $\Phi$ is the standard normal distribution function. At $s=n$ the finite optimum is
\begin{equation}\label{eq:exactnoise}
 U^*(\A_t)=\frac{1}{2^n-1}\sum_{j=1}^{\min(t,n)}
             \binom nj\psi(\rho^j).
\end{equation}
\end{corollary}
\begin{proof}
For $J_s\sim\mathrm{Bin}(s,1/2)$ we have $\alpha=(2^s\Pr(J_s\le t)-1)/(2^n-1)$. The central limit theorem gives $\alpha\to2^{-b}\Phi(z)$. Eventually $p<1/2$ and $(n/2)\ln(1-2p)=-np+O(np^2)\to-c$. Apply~\eqref{eq:noise} and continuity. For the exact formula, $v_a$ decreases weakly with $|a|$. Storing $X$ and reading the queried positions whenever $|a|\le t$ realizes the $d$ largest terms in~\eqref{eq:bracket}.
\end{proof}

\begin{figure}[ht]
\centering
\begin{tikzpicture}
\begin{axis}[width=.95\linewidth,height=6.5cm,xmin=8,xmax=56,ymin=0,ymax=1.03,
xtick={8,16,24,32,40,48,56},ytick={0,.25,.5,.75,1},
xlabel={Read budget \(t\)},ylabel={Gain (bits per query)},
axis lines=left,axis line style={slate},tick align=outside,
ticklabel style={font=\footnotesize\sffamily},label style={font=\small\sffamily},
ymajorgrids,grid style={faint!50},legend style={draw=none,fill=white,font=\small,at={(.04,.93)},anchor=north west,cells={anchor=west}}]
\draw[densely dotted,slate] (axis cs:32,0)--(axis cs:32,1);
\addplot[ink,line width=1.1pt] table[x=t,y=zero,col sep=comma]{noise.csv};
\addlegendentry{$p=0$}
\addplot[sea,line width=1.2pt,dashed] table[x=t,y=small,col sep=comma]{noise.csv};
\addlegendentry{$p=1/256$}
\addplot[rust,line width=1.2pt,dashdotted] table[x=t,y=medium,col sep=comma]{noise.csv};
\addlegendentry{$p=1/64$}
\end{axis}
\end{tikzpicture}
\caption{Exact gain for $n=s=64$ from~\eqref{eq:exactnoise}. The dotted line marks half of the record. Reading more bits reveals more parities, while the attenuation $\rho^j$ limits the contribution of high-weight questions. The three curves use the same noiseless storage channel after observation.}
\end{figure}
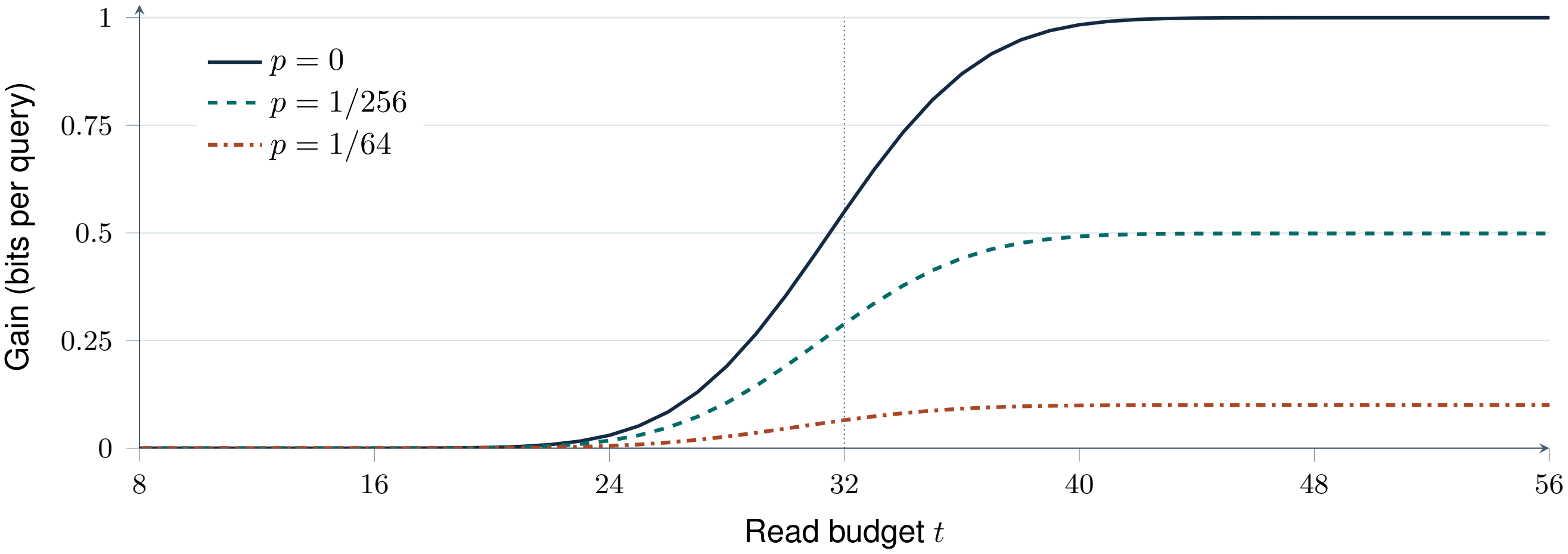
\noindent
The finite-size estimate is an absolute error bound. If $\alpha$ is very small, its error term can exceed the leading term. Equation~\eqref{eq:clt} concerns the joint limit $np\to c<\infty$. For fixed $0<p\le1/2$,~\eqref{eq:noise} instead implies convergence of the optimal gain to zero, since $\alpha\le1$ and $\rho^{n/2}\to0$.

\section{Optimal compression with complete readout}\label{sec:pairs}
Return to arbitrary weights and additive noise independent of the state as in~\eqref{eq:model}. The reader sees the entire label. The encoder has at most $K$ labels, where $1\le K\le M$ is an integer and need not be a power of two. Define the cost of a difference by
\begin{equation}\label{eq:cost}
 D(z)=\sum_{a:\,a\cdot z=1}v_a,\qquad
 \delta=\min_{z\ne0}D(z).
\end{equation}
A query contributes exactly when its observed sign changes under translation by $z$. The cost can vanish even for distinct observations if no informative query separates them.

\begin{theorem}[Pairing along a minimum-cost direction]\label{thm:pair}
For every integer $1\le K\le M$,
\begin{equation}\label{eq:pair}
 \UK\ \le\ \U-2\left(1-\frac{K}{M}\right)\delta .
\end{equation}
Equality holds for every $M/2\le K\le M$. In that range, choose any minimizer $z_*\ne0$ in~\eqref{eq:cost} and merge $M-K$ disjoint pairs $\{x,x\oplus z_*\}$. All remaining observations receive distinct labels.
\end{theorem}
\begin{proof}
A deterministic encoder induces a partition $\C$ into $L\le K$ nonempty cells. Fix one cell $C$ of size $m$ and define $u_a=m^{-1}\sum_{x\in C}\chi_a(x)$. Conditional on that label, $X$ is uniform in $C$, so the mean of $Y_a$ is $\eta_a u_a$. The contribution of $C$ to the loss of gain relative to full observation is
\begin{align}
 \ell(C)
 &=\frac mM\sum_{a\ne0}w_a\big[\psi(\eta_a)-\psi(\eta_a u_a)\big]\notag\\
 &\ge \frac mM\sum_{a\ne0} v_a(1-u_a^2)\label{eq:quadratic}\\
 &=\frac{4}{mM}\sum_{\{x,y\}\subseteq C}D(x\oplus y)
 \ \ge\ \frac{2(m-1)}{M}\delta .\label{eq:cell}
\end{align}
The first inequality follows from Lemma~\ref{lem:psi}. The sum in~\eqref{eq:cell} is over unordered distinct pairs. If the sign is negative $k$ times in $C$, exactly $k(m-k)$ pairs disagree, and $1-u_a^2=4k(m-k)/m^2$. Interchanging the two sums proves the identity. There are $m(m-1)/2$ pairs, which proves the last inequality. Summing gives
$\U-U\ge 2(M-L)\delta/M\ge 2(M-K)\delta/M$.

Translation by $z_*$ is a fixed-point-free involution and hence partitions the cube into $M/2$ disjoint pairs. If $K\ge M/2$ there are at least $M-K$ such pairs. Each selected pair loses precisely $2\delta/M$, since on a pair each $u_a$ is zero or has absolute value one. Singletons lose nothing. This attains the bound, and the random-tape argument of Section~\ref{sec:model} rules out any improvement by randomization.
\end{proof}

\subsection{When the pairing bound remains exact}\label{sec:affine}
Call $v$ fully supported if $v_a>0$ for every nonzero $a$. For this case define
\[
 r_*=\max\big\{\dim H:\ H\le\F^n,\ D(z)=\delta
                        \ \forall z\in H\setminus\{0\}\big\}.
\]
Here $H\le\F^n$ means a linear subspace. The span of a minimizer shows $r_*\ge1$.

\begin{corollary}[Equality criterion for every alphabet size]\label{cor:affine}
Under full support, equality in~\eqref{eq:pair} holds if and only if $K\ge2^{n-r_*}$. A deterministic partition attains that bound exactly when it uses $K$ cells, each an affine subspace whose nonzero differences all have cost $\delta$.
\end{corollary}

\begin{proof}
For any two distinct points, some character separates them. Thus full support implies $\delta>0$ and equality forces $L=K$. The last inequality of~\eqref{eq:cell} forces each nonzero difference inside a cell to have minimum cost. Lemma~\ref{lem:psi} and positivity force $u_a\in\{0,\pm1\}$ for every character.

Fix $x_0\in C$ and put $H=\Span_{\F}\{x\oplus x_0:x\in C\}$. Let $\mu$ denote the uniform law on $C\oplus x_0$ and $\widehat\mu(a)=\sum_x\mu(x)\chi_a(x)$. For $a\in H^\perp$ this coefficient is one. Otherwise some point of $C\oplus x_0$ has sign $-1$ while zero has sign $+1$. Thus $|\widehat\mu(a)|<1$ and the equality condition forces it to vanish. These are exactly the coefficients of the uniform law on $H$, since translating within $H$ by any point of negative sign cancels the sum. Orthogonality of all $M$ characters makes this transform injective. Hence $C=x_0\oplus H$.

It follows that $|C|\le2^{r_*}$ and $K\ge M/2^{r_*}$. Conversely choose a maximizing $H$ and begin with all its cosets. Split any nonsingleton coset into two translates of a subspace of codimension one within its direction space. This raises the number of cells by one and preserves minimum cost for every internal nonzero difference. Iterating reaches every integer up to $M$. On an affine subspace a character is constant or perfectly balanced, so both inequalities in the cell calculation are equalities. This proves sufficiency as well.
\end{proof}

For uniform queries without noise, $D(z)=M/(2N)$ for every nonzero $z$, hence $r_*=n$. In this case $\UK=(K-1)/(M-1)$ for every $K$. Full support matters. If $\eta_a=0$ for every $a\ne0$, all partitions are optimal.

\section{An exact formula down to two omitted bits}\label{sec:square}
Assume now $n\ge2$, uniform nonempty queries and independent coordinate flips of common probability $p\in[0,1/2]$. By permutation symmetry $D(z)=D_j$ when $|z|=j$. The first cost increment $D_2-D_1$ will suffice for the next bound.

\begin{lemma}[Ordering of differences]\label{lem:ordering}
$D_1\le D_2\le\cdots\le D_n$. All inequalities are strict if $0<p<1/2$.
\end{lemma}
\begin{proof}
Put $b_l=\rho^{2l}$ with $\rho=1-2p$. Using~\eqref{eq:series} in~\eqref{eq:cost} and expanding products gives, for $|z|=j$,
\begin{equation}\label{eq:ordering}
 D_j=\frac1{2N}\sum_{l\ge1}c_l
 \left[(1+b_l)^n-(1-b_l)^j(1+b_l)^{n-j}\right].
\end{equation}
Indeed twice the sum of $b^{|a|}$ over $a\cdot z=1$ equals
$\sum_a b^{|a|}(1-\chi_a(z))$. The unsigned sum factors into $(1+b)^n$, and the signed one into $(1-b)^j(1+b)^{n-j}$. Each summand is nondecreasing in $j$. If $0<\rho<1$, then $0<(1-b_l)/(1+b_l)<1$ and every summand is strictly increasing.
\end{proof}

\begin{extension}[Edges and coordinate squares]\label{thm:square}
Let $x_+=\max\{x,0\}$. Under the assumptions of this section, for $1\le K\le M$,
\begin{equation}\label{eq:square}
 \UK\le\U-2(1-K/M)D_1-(1-2K/M)_+(D_2-D_1).
\end{equation}
Equality holds for $K\ge M/4$. When $0<p<1/2$, the bound is strict for $K<M/4$. For this noise range and $K\ge M/4$, a deterministic partition is optimal if and only if it uses exactly $K$ cells, all singletons or edges for $K\ge M/2$, and all edges or coordinate squares for $K\le M/2$. Only edges occur at $K=M/2$.
\end{extension}

\begin{proof}
\emph{Counting same-color pairs.}
Color each vertex by the parity of its Hamming weight. Inside a cell $C$ of size $m$, let $e$ vertices be even and $o=m-e$ odd. Every same-color pair has distance at least two. The number $P_C$ of such pairs satisfies
\[
 P_C=\binom e2+\binom o2
     =\frac{m(m-2)+(e-o)^2}{4}
     \ge\frac{m(m-2)_+}{4}.
\]
The last step uses $P_C\ge0$ for singletons. All pairs cost at least $D_1$, and each same-color pair costs at least $D_2$. The pair sum in~\eqref{eq:cell} now gives
\begin{equation}\label{eq:squarecell}
 \ell(C)\ge\frac{2(m-1)}{M}D_1
                   +\frac{(m-2)_+}{M}(D_2-D_1).
\end{equation}
If the encoder uses $L\le K$ cells, then $\sum_C(|C|-2)_+\ge(M-2L)_+\ge(M-2K)_+$. Summing~\eqref{eq:squarecell} proves~\eqref{eq:square}.

\emph{Attainment.}
For $K\ge M/2$ apply Theorem~\ref{thm:pair} along one coordinate. For $M/4\le K\le M/2$, first partition into $M/4$ squares by fixing all but two coordinates. Split $K-M/4$ of the squares into two parallel edges each. An edge has one pair at distance one. A square has four cross-color pairs at distance one and two same-color pairs at distance two. Both cell types are affine, so every character is constant or balanced. Thus~\eqref{eq:quadratic} and~\eqref{eq:squarecell} are equalities. No cell is a singleton, so the sum of the positive parts is exactly $M-2K$. The same argument holds for any partition of the stated types.

\emph{Necessity for strictly intermediate noise.}
Here $D_1>0$ and $D_2>D_1$. Equality requires $L=K$. At or above $M/2$, the pairing bound applies. Every internal pair must then be at distance one. A bipartite graph has no triangle, so such a cell has size at most two.

For $K\le M/2$, equality in $\sum_C(|C|-2)_+\ge M-2K$ excludes singletons. In every cell $e=o$, since otherwise the count of same-color pairs is strictly larger than $m(m-2)/4$. Every even vertex must be adjacent to every odd vertex in that cell, by strict monotonicity in Lemma~\ref{lem:ordering}. Two distinct cube vertices have at most two common neighbors. Indeed, a common neighbor gives a path of length two between them, so they differ in two coordinates, and a common neighbor must flip one of those two coordinates. Consequently $e=o\le2$. In the case $e=o=2$ the four vertices are exactly a coordinate square. The case $e=o=1$ gives an edge. Since such cells cover at most $4K$ vertices, equality is impossible below $M/4$.
\end{proof}

\begin{corollary}[Dropping one or two coordinates]\label{cor:drop}
At $K=2^{n-b}$ for $b=1,2$ and $b\le n$, storing any $n-b$ raw coordinates achieves
\begin{equation}\label{eq:drop}
 \UK=\frac{1}{2^n-1}\sum_{j=1}^{n-b}\binom{n-b}{j}\psi\big((1-2p)^j\big).
\end{equation}
\end{corollary}
\begin{proof}
The partition consists of parallel edges or coordinate squares, hence is optimal. A parity supported on stored coordinates has its full posterior. For every other parity, averaging over a missing coordinate sets the conditional mean to zero. Count the supported parities of each weight. For $n=1$ the one-coordinate statement follows directly from a constant record.
\end{proof}

\begin{figure}[ht]
\centering
\begin{tikzpicture}
\begin{axis}[width=.93\linewidth,height=5.7cm,
xmin=.75,xmax=16.25,ymin=0,ymax=.35,
xtick={1,2,4,6,8,10,12,14,16},ytick={0,.1,.2,.3},
xlabel={Number of record labels \(K\)},ylabel={Gain (bits per query)},
axis lines=left,axis line style={slate},tick align=outside,
ticklabel style={font=\footnotesize\sffamily},label style={font=\small\sffamily},
ymajorgrids,grid style={faint!50},legend style={draw=none,fill=white,font=\scriptsize\sffamily,at={(.02,.97)},anchor=north west,cells={anchor=west}}]
\draw[densely dotted,slate] (axis cs:4,0)--(axis cs:4,.146);
\draw[densely dotted,slate] (axis cs:8,0)--(axis cs:8,.22);
\addplot[rust,dashed,thick] table[x=K,y=pair,col sep=comma]{curve.csv};
\addlegendentry{Pairing bound}
\addplot[sea,line width=1.2pt] table[x=K,y=square,col sep=comma]{curve.csv};
\addlegendentry{Two-distance bound}
\addplot[only marks,mark=*,mark size=1.7pt,ink] table[x=K,y=opt,col sep=comma]{curve.csv};
\addlegendentry{Partition optimum}
\end{axis}
\end{tikzpicture}
\caption{Uniform queries, $n=4$, $p=0.1$. Independent subset optimization gives each point. The pairing bound is exact for $K\ge8$. The two-distance bound is exact for $K\ge4$ and strict at the three smaller integers. Lines join integer values only.}\label{fig:faces}
\end{figure}
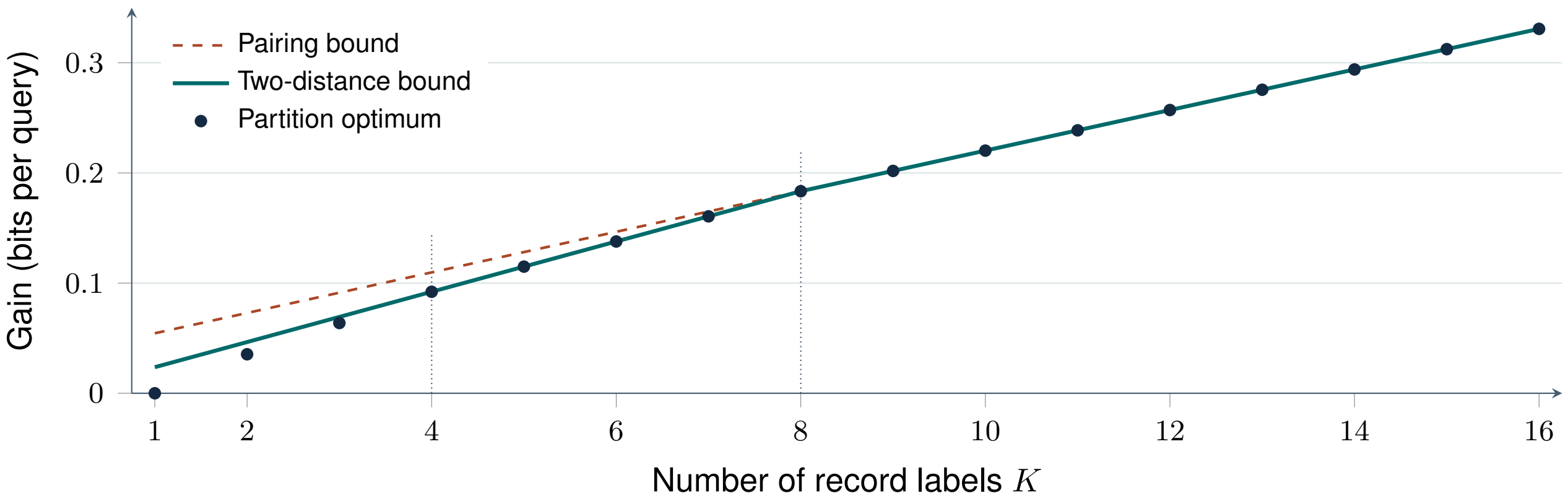

For $n=3$, $p=0.1$ and $K=4$, the spectral and prefix bounds are $0.227573$ and $0.206691$. Equation~\eqref{eq:drop} gives the sharper exact value
\[
 \frac{2\psi(0.8)+\psi(0.64)}7=0.197418823870\ldots .
\]
For $n=4$ and $K=4$, the corresponding value is $[2\psi(0.8)+\psi(0.64)]/15=0.092128784472\ldots$. Figure~\ref{fig:faces} displays the two distinct ranges at this noise level.

\subsection{Exact optimization on finite alphabets}\label{sec:dp}
For any finite observation experiment, let $B(C)$ be the contribution to total expected loss from giving all observations in $C$ one common label and predicting their conditional mixture. For log loss,
\[
 B(C)=P_X(C)\sum_q w_q H(Y_q\mid X\in C),\qquad B(\varnothing)=0,
\]
with the conditional expression used only for nonempty $C$. Define $L_j(C)$ as the smallest total contribution of cells partitioning $C$ with at most $2^j$ labels.

\begin{proposition}[Two subset recursions]\label{prop:dp}
For complete readout, $L_0=B$ and
\begin{equation}\label{eq:dp}
 L_j(C)=\min_{A\subseteq C}\{L_{j-1}(A)+L_{j-1}(C\setminus A)\}.
\end{equation}
For an arbitrary cap $k$ write $T_k(C)$ for the analogous minimum. For any fixed $x_C\in C$ and $k\ge1$,
\begin{equation}\label{eq:dp2}
 T_k(C)=\min_{x_C\in A\subseteq C}
            \{B(A)+T_{k-1}(C\setminus A)\}.
\end{equation}
Here $T_k(\varnothing)=0$ for $k\ge0$, and $T_0(C)=+\infty$ for nonempty $C$.
\end{proposition}
\begin{proof}
The first label bit induces the split in~\eqref{eq:dp}. After the split each side can use any $j-1$ bit code, independently. Conversely, prepend a different first bit to each side. For~\eqref{eq:dp2}, the unique block of a partition containing $x_C$ leaves at most $k-1$ blocks. Every candidate on the right produces a feasible partition. These two directions prove both recursions.
\end{proof}

With $M=|\X|$ and block costs precomputed,~\eqref{eq:dp} takes $O(s3^M)$ scalar operations and $O(2^M)$ working memory with two layers. Indeed $\sum_{C\subseteq\X}2^{|C|}=3^M$. The recursions optimize over all deterministic encoders. They are computationally expensive even when the original input is only a few bits long.

For two independent linear forms $a,b$ the gain is exactly
$v_a+v_b+v_{a\oplus b}$. Each other character averages to
zero on every common fiber. The recursion provides a direct
comparison against unrestricted records.

\section{Other losses and computation budgets}\label{sec:extensions}
The next two results allow arbitrary finite answer alphabets. The first assumes equiprobable observations. The second applies to any fixed observation law and any predictor class with a common rank bound.

\subsection{A spanning-forest bound for posterior clustering}
For a probability vector $h$ and class $y$, use the unnormalized Brier loss $\norm{h-e_y}_2^2$, where $e_y$ is the corresponding unit vector. For a posterior $p$, expanding the square gives
\begin{equation}\label{eq:brier}
 \E_{Y\sim p}\norm{h-e_Y}_2^2=1-\norm p_2^2+\norm{h-p}_2^2 .
\end{equation}
This makes the best prediction within a cell its mean posterior, a special case of centroid-based clustering~\cite{bregman}. Suppose the $M$ observations are equiprobable. Set
\[
 f(x)=(\sqrt{w_q}\,p_q(x))_{q\in\Q},\qquad
 c(x,y)=\frac{\norm{f(x)-f(y)}_2^2}{2M}.
\]
Use the complete graph on $\X$ with these nonnegative edge costs. Let $F_K$ be the minimum cost of a spanning forest with exactly $K$ components, including isolated vertices. For $2K\ge M$, let $P_K$ be the minimum cost of a matching with $M-K$ edges.

\begin{theorem}[Forest and matching bounds]\label{thm:forest}
Let $L^*_B(K)$ denote the optimal Brier risk with at most $K$ fully readable labels and $L_B(X)$ the full-observation Bayes risk. Then
\begin{equation}\label{eq:forest}
\begin{gathered} F_K\le L_B^*(K)-L_B(X)\quad(1\le K\le M),\colspace{}
 L_B^*(K)-L_B(X)\le P_K\quad(2K\ge M).\end{gathered}
\end{equation}
If a minimum forest has only singleton and two-vertex components, both bounds coincide.
\end{theorem}
\begin{proof}
For a cell $C$ of size $m$, let $\bar f_C=m^{-1}\sum_{x\in C}f(x)$. By~\eqref{eq:brier} its excess contribution is
\[
\begin{gathered} \frac1M\sum_{x\in C}\norm{f(x)-\bar f_C}_2^2
  =\frac1{mM}\sum_{\{x,y\}\subseteq C}\norm{f(x)-f(y)}_2^2
  \colwrap{}=\frac2m\sum_{\{x,y\}\subseteq C}c(x,y).\end{gathered}
\]
The first equality follows by expanding both sums around $\bar f_C$ and canceling the centered cross terms. A uniformly chosen center in $C$ gives a star in which each edge appears with probability $2/m$. Some star has cost at most the displayed expectation. For a singleton take no edges. The union over cells is a forest with at most $K$ components. Deleting edges until it has $K$ components cannot increase cost. This proves the lower bound.

For the upper bound, merge each matched pair and leave the other vertices separate. The two-point identity above gives exactly its edge cost. If an optimal forest already has this form it is itself a feasible matching, proving equality.
\end{proof}

\subsection{Prediction matrices and realizable rank}
For deterministic predictions $h_q(x)$ on the same alphabet as $p_q(x)$ define a matrix operator
\begin{equation}\label{eq:op}
 \mathcal T(h)_{x,(q,y)}
   =\sqrt{P_X(x)w_q}\left(h_q(x)_y-\sum_{x'}P_X(x')h_q(x')_y\right).
\end{equation}
The map $x\mapsto h_q(x)$ includes the encoder, the reader and all subsequent computation. A machine model fixes which such maps are feasible. Let $T=\mathcal T(p)$ have decreasing singular values $\sigma_i$, padded with zeros.

\begin{theorem}[Excess risk from a rank restriction]\label{thm:rankprogram}
Suppose every feasible deterministic program satisfies $\rank\mathcal T(h)\le d_0$. Write $L_B(h)$ and $L_{\log}(h)$ for the two expected risks. Then
\begin{equation}\label{eq:tail}
 \begin{aligned}
 L_B(h)-L_B(X)&\ge\sum_{i>d_0}\sigma_i^2,\\
 L_{\log}(h)-L_{\log}(X)&\ge\frac{1}{\ln2}\sum_{i>d_0}\sigma_i^2 .
 \end{aligned}
\end{equation}
These bounds hold for random programs scored on the realized prediction, provided the rank restriction holds on every fixed tape.
\end{theorem}
\begin{proof}
Apply~\eqref{eq:brier} and subtract the column means.
Centering decreases the squared error, so the excess risk
is at least $\norm{T-\mathcal T(h)}_{\mathrm F}^2$. Let $P$ project onto the column space of $\mathcal T(h)$. Then
\[
 \norm{T-\mathcal T(h)}_{\mathrm F}^2
 \ge \norm{(I-P)T}_{\mathrm F}^2
 =\norm{T}_{\mathrm F}^2-\norm{PT}_{\mathrm F}^2
 \ge\sum_{i>d_0}\sigma_i^2.
\]
The last step is the projection argument of Proposition~\ref{prop:spec}, also the lower-bound direction of the Eckart--Young theorem~\cite{ey}.

For completeness, let $p,h$ be probability vectors and $A=\{i:p_i\ge h_i\}$. Write $u=p(A)$ and $v=h(A)$. Grouping terms in the divergence by $A$ and its complement leaves a binary divergence plus two nonnegative conditional divergences. In natural units the binary divergence as a function of $u$ has value and first derivative zero at $v$ and second derivative $1/[u(1-u)]\ge4$. Integration twice gives at least $2(u-v)^2$. The endpoints follow by continuity or infinite divergence. Since $u-v=\norm{p-h}_1/2$, and the positive and negative parts each have mass $u-v$,
\[
 \KL(p\Vert h)\ge\frac{\norm{p-h}_1^2}{2\ln2}
             \ge\frac{\norm{p-h}_2^2}{\ln2}.
\]
For the last inequality each part's sum of squares is at most the square of its mass. Average this bound using~\eqref{eq:score} with the full observation. The same centering and projection argument applies. Finally average over independent tapes.
\end{proof}

Every prediction based on an $s$-bit record has centered rank at most $2^s-1$. For the readers in Lemma~\ref{lem:tree}, each centered prediction coordinate lies in $\V$, so one may take $d_0=d$. The row weighting in~\eqref{eq:op} is a fixed linear map and cannot increase dimension. A time budget by itself supplies neither of these particular ranks. If the realizable rank reaches $\rank T$, the right side of~\eqref{eq:tail} vanishes.

\subsection{A single-output circuit with a hard budget}
Return to uniform noiseless parity queries and $s\le n$. An encoder can write arbitrary bits. After learning $q$, a reader may choose at most $t$ distinct addresses without seeing any of their values. A directed acyclic circuit takes those bits, uses at most $g$ Boolean gates of fan-in at most two and has depth at most $h$ measured in gates. XOR, direct wires and constants are permitted. One signal reaches the decoder, which may calibrate its posterior using the query and this signal alone. Circuit selection and calibration are free. Budgets are nonnegative integers.

\begin{theorem}[Exact circuit optimum]\label{thm:gate}
With $m=\min\{s,t,g+1,2^h\}$ the optimal gain is
\begin{equation}\label{eq:gate}
 U^*_{\rm circuit}=\frac{1}{2^n-1}\sum_{j=1}^{m}\binom sj .
\end{equation}
\end{theorem}
\begin{proof}
Remove all nodes that cannot reach the output. If the remaining circuit has $G$ gates and $L$ distinct variable inputs, the underlying connected graph has at least $G+L-1$ edges, even allowing additional constant nodes. There are at most $2G$ input wires to gates. Hence $L\le G+1$, including a direct wire. Unfolding backward from one output through at most $h$ levels gives at most $2^h$ input occurrences. A constant output uses none. Consequently every signal depends on at most $m$ record bits, with a set fixed by $q$. Observing these bits is at least as informative as receiving their function. Corollary~\ref{cor:timing} gives the upper bound.

Store the first $s$ raw bits. For a supported query of weight $1\le j\le m$, recursively split its inputs into groups of sizes $\lfloor j/2\rfloor$ and $\lceil j/2\rceil$ and XOR their outputs, stopping at a wire for $j=1$. This uses $j-1$ gates. The depth is at most $\lceil\log j\rceil$ because each group has size at most $2^{\lceil\log j\rceil-1}$ for $j\ge2$. All remaining queries receive a constant and the prior. Counting successful queries proves~\eqref{eq:gate}, including $m=0$.
\end{proof}

At $n=s=t=8$ and depth two, three gates suffice to attain $162/255$. Seven gates and depth three yield one. Allowing multiple outputs followed by a free combining operation would change the premise of the counting argument.

\section{A resource region and changes of representation}\label{sec:region}
Fix the experiment of Section~\ref{sec:model}. Fix a machine and a finite collection $\mathcal P$ of permitted procedures, including a procedure that predicts the prior at zero cost. A procedure includes the encoder, maintenance rule if applicable, reader and predictor. Its expected loss is $L(P)$. Its vector $c(P)$ can include worst-case build work, storage, work per update, bits read per question and local circuit size. For updates, prescribe a common set of allowed changes and require correctness on every allowed history. A distribution over evaluation states must be fixed when loss is averaged. A code table depending on the data belongs to the record.

Write $H_0=\sum_q w_q H(Y_q)$. With coordinatewise order define
\begin{align}
 \mathcal R_{\mathcal P}
  &=\{(b,D):\exists P\in\mathcal P,\ c(P)\le b,\ L(P)\le D\},\label{eq:region}\\
 U^*(b)&=H_0-\min_{c(P)\le b}L(P),\notag\\
 t_{\min}(u;b_{-t})&=\min\{t:U^*(b_{-t},t)\ge u\}.\notag
\end{align}
Here $t$ is a nonnegative integer coordinate, $b_{-t}$ denotes all others and $\min\varnothing=\infty$. Increasing $t$ retains every feasible procedure. Thus
\[
 t_{\min}(u;b_{-t})\le t\quad\Longleftrightarrow\quad U^*(b_{-t},t)\ge u .
\]
This generalized inverse is a consequence of the definitions. Sections~\ref{sec:sharp} and~\ref{sec:newmodel} give operational bounds. In a finite experiment with free final prediction, a single optimal posterior per deterministic transcript suffices to make the decoder list finite.

\begin{proposition}[Cost of changing representation]\label{prop:sim}
For two fixed records $A(X)$ and $B(X)$, suppose every bit of $B$ is computable from $A$ by a decision tree of depth at most $k$. Then any question-specific $t$-probe procedure on $B$ has an exact simulation on $A$ in at most $kt$ probes, with free local computation. This factor is sharp even for invertible changes of representation.
\end{proposition}
\begin{proof}
Replace each requested bit by its tree on $A$, then resume the original path with the recovered value. Induction over the reads gives the same transcript on every input. For $k,t\ge1$, let $A$ consist of $kt$ independent fair bits. In each of $t$ disjoint groups replace the first bit by the group parity to obtain $B$. Repeating the replacement recovers $A$. Asking for the overall parity needs $t$ parity bits of $B$. With fewer than $kt$ reads of $A$, each leaf leaves a fair bit unconstrained, so its posterior is the prior. Both representations have entropy $kt$.
\end{proof}

A storage budget and a read budget can have incomparable effects. In the four-bit example $(s,t)=(4,4)$ and $(5,2)$ permit perfect prediction. Their coordinatewise minimum $(4,2)$ does not. No single threshold on a fixed linear price can reproduce this entire feasible set on the real budget plane. Indeed, the midpoint $(4.5,3)$ allows only four stored bits and three reads, giving $14/15$, whereas every half-space containing the endpoints contains their midpoint.

\section{Redundant storage and finite access budgets}\label{sec:redundancy}
Return to the additive-noise parity experiment~\eqref{eq:model}. Allow $s>n$. The earlier basis construction runs out of independent vectors. The following argument needs only pairwise independence of the randomly generated parities. As before, the query precedes all reads.
\begin{theorem}[Coverage for any downward closed family]\label{thm:coverage}
For any $s\ge0$ and any nonempty downward closed read family $\A$ with $d=|\A|-1$,
\begin{equation}\label{eq:coverage}
 \frac{d}{N+d}\,\U\ \le\ U^*(\A)\ \le\ \sum_{i=1}^{\min(d,N)} v_{(i)}.
\end{equation}
The lower bound uses a fixed linear record and nonadaptive reads. The upper bound allows arbitrary records and adaptive reads.
\end{theorem}
\begin{proof}
The upper bound follows from Proposition~\ref{prop:spec} exactly as in Theorem~\ref{thm:access}. The rank cannot exceed $N$. The case $d=0$ is immediate. For $d>0$ draw $s$ independent uniform vectors $b_i\in\F^n$, allowing repetitions and zero. Store $b_i\cdot X$. For each nonempty $J\in\A$ define $b_J=\bigoplus_{i\in J} b_i$. Any two distinct nonzero incidence vectors are linearly independent over $\F$. Applied to each independent column of the random matrix of rows $b_i$, the two sums are therefore independent fair bits. Hence $b_J,b_{J'}$ are independent uniform vectors for $J\ne J'$.

Fix $a\ne0$ and let $Z_a$ count admissible nonempty sets with $b_J=a$. Then
\[
\begin{gathered} \E Z_a=\frac dM,\qquad \E Z_a^2=\frac dM+\frac{d(d-1)}{M^2},\colspace{}
 \Pr(Z_a>0)\ge\frac{(\E Z_a)^2}{\E Z_a^2}=\frac{d}{N+d}.\end{gathered}
\]
The inequality is Cauchy--Schwarz applied to $Z_a\mathbf1_{\{Z_a>0\}}$. When covered, use the first witnessing set in a fixed order. The read bits determine $\chi_a(X)$ and hence the full posterior. Otherwise output the prior. Summing the coverage probabilities with weights $v_a$ proves the expectation bound. Some fixed matrix reaches that expectation.
\end{proof}
\noindent The matrix and the map from questions to subsets can be chosen before observing $X$. The proof gives no economical implementation of that map.

\subsection{Two exact cases and a circuit consequence}
For $\A_1$ the upper bound is attained by storing the highest-value $\min(s,N)$ parities. For uniform noiseless questions and $s=n+1$ store the raw bits and their total parity. The only nonempty zero sum of the rows uses all $s$ indices. Each nonzero target has exactly two representing subsets, complements of one another. When $2t<s$ there are no collisions among subsets of size at most $t$. When $2t\ge s$, every target is covered. Thus the optimum is $\min(1,d(s,t)/N)$.

Under the single-output, nonadaptive rules of Theorem~\ref{thm:gate}, the bounds in~\eqref{eq:coverage} hold with $d=d(s,m)$ for $m=\min(s,t,g+1,2^h)$. The upper bound uses the dependency argument there. The lower bound uses a balanced XOR on a witnessing subset. Free adaptive selection of later gate inputs would require a different converse.

\section{Sharp thresholds for uniform parities}\label{sec:sharp}
Let $U^*(s,t)$ refer to uniform noiseless nonempty queries and $\A_t$. Write $t_\gamma$ for the least worst-case number of bit reads with $U^*(s,t)\ge\gamma$. The full gain is one bit. With $d=d(s,t)$ and $0<\gamma<1$, Theorem~\ref{thm:coverage} gives
\begin{equation}\label{eq:counttest}
 d\ge\gamma N\ \ \text{is necessary},\qquad
 d\ge\frac{\gamma}{1-\gamma}N\ \ \text{is sufficient}.
\end{equation}
For example, if $d/N\to0$ the optimal gain vanishes. If $d/N\to\infty$ it tends to one. The same dichotomy holds with the count for any downward closed family, even if its geometry is different.

\begin{theorem}[Storage proportional to input length]\label{thm:linear}
Suppose $s=s_n$ and $s/n\to r$ with $1<r<\infty$. Define $\alpha_n=h_2^{-1}(n/s)$ on the increasing branch of binary entropy for large $n$. For each fixed $0<\gamma<1$,
\[
 t_\gamma=s\alpha_n+\frac{\log s}{2h_2'(\alpha_n)}+O_{r,\gamma}(1).
\]
\end{theorem}
\begin{proof}
For $z=t/s$ in a compact subinterval of $(0,1/2)$, the ratio of consecutive terms going down from $\binom st$ is at most $t/(s-t+1)$, uniformly less than one. Summing a geometric series and using Stirling's formula gives
\[
 \log d(s,t)=s h_2(z)-\tfrac12\log s+O(1).
\]
Take $t$ equal to the proposed center plus a bounded real offset $a$, rounded down. The $\alpha_n$ stay in such a compact interval, with $h_2'(\alpha_n)=\log((1-\alpha_n)/\alpha_n)$ bounded above and away from zero. Taylor expansion yields
\[
 \log d(s,t)=n+a h_2'(\alpha_n)+O_r(1)+O_r((\log s+|a|)^2/s).
\]
The first remainder is uniform for fixed offsets and includes rounding. Since $\log N=n+o(1)$, a sufficiently negative constant $a$ violates the necessary test. A sufficiently positive one satisfies the sufficient test. Monotonicity gives the claim.
\end{proof}
\subsection{Finite thresholds at quadratic storage}
For $s=n^2$ set $c_0=1$, $c_j=c_{j-1}(s-j+1)/j$ and accumulate $d=\sum_{j=1}^t c_j$ with integer arithmetic. Stop first at $100d\ge99N$ and then at $d\ge99N$. Denote the stopping times by $L$ and $T$. They bracket $t_{.99}$. The last columns bound $U^*(s,L-1)$ from above and $U^*(s,T)$ from below.
\begin{center}\small
\setlength{\tabcolsep}{3pt}\begin{tabular*}{\linewidth}{@{\extracolsep{\fill}}rrrrrr@{}}
\toprule
$n$ & Storage & $L$ & $T$ & Upper & Lower\\
\midrule
1,024 & 128 KiB & 67 & 68 & 0.000234 & 0.999982\\
4,096 & 2 MiB & 234 & 234 & 0.022592 & 0.999382\\
65,536 & 512 MiB & 2,994 & 2,994 & 0.000734 & 0.999050\\
\bottomrule
\end{tabular*}
\end{center}
\noindent At $n=4{,}096$, $234$ is exact for the stated target. The optimum gain at that budget and the minimum budget for perfect prediction are separate questions.

\section{How many bits must an update change?}\label{sec:updates}
\subsection{When preprocessing pays}
Return to the example in the introduction. Charge one unit per
bit read, bit written or binary exclusive-or gate. Starting with the raw bits stored,
an exact answer on $j$ inputs uses $j$ reads and $j-1$ gates.
Storing the total parity allows $j$ to be replaced by $\min(j,5-j)$.
The sums over the 15 queries are $49$ and $35$ operations.
Building the extra bit takes eight operations and maintaining it
takes three per flip. Thus for $r$ flips and $J$ uniform questions
with no cache across questions, storing the extra bit saves work
in expectation exactly when $J>15(8+3r)/14$ for these two
implementations. The next bound applies to every representation
and counts only stored bits that have to change.

\subsection{A bound for arbitrary updates}
Suppose the noiseless observation changes from $x$ to $x\oplus h$, where $h\ne0$ is fixed. The same record map must be maintained. Count changed stored bits, irrespective of the instructions used to change them. This is a lower bound on bit writes for a materialized record. Let $I_a=I(\chi_a(X);V_a)$ under the uniform input law and let $U=N^{-1}\sum_{a\ne0}I_a$. For a read family $\A$ including the empty set put $D=|\A|$ and $D_i=|\{J\in\A:i\in J\}|$.

\begin{theorem}[Access and update inequality]\label{thm:update}
For any deterministic binary record and downward closed read family, even with adaptive reading, put $p_i(h)=\Pr\{R_i(X)\ne R_i(X\oplus h)\}$. Then
\begin{equation}\label{eq:update}
 \sum_i D_i p_i(h)\ \ge\ \sum_{a\cdot h=1} I_a^2
 \ \ge\ \frac{M}{2}\left[1-\frac{2N}{M}(1-U)\right]_+^2 ,
\end{equation}
where $[z]_+=\max(0,z)$. The first inequality uses no distribution on the questions.
\end{theorem}
\begin{proof}
Put $\phi_J(x)=\prod_{i\in J}(-1)^{R_i(x)}$ for $J\in\A$, including $\phi_\varnothing=1$. Set $z_a=(\E\chi_a(X)\phi_J(X))_{J\in\A}$. For $a$, give each leaf its posterior mean $f_a=\E[\chi_a(X)\mid V_a]$. Delete repeat reads. Stop each impossible branch at its first unreachable node and give it value zero. The tree now defines a function on the full cube of $s$ formal memory bits, bounded in absolute value by one. Every path has its address set in $\A$, including each first impossible branch, since the last probe was chosen at a reachable node.

Expand the leaf indicators in products of formal memory signs. Downward closure restricts the expansion to $\A$. Under the fictitious uniform law on the full memory cube these products are orthonormal. The coefficient vector $c_a$ has norm at most one by Parseval. Evaluating on real records and using Lemma~\ref{lem:psi} gives
\[
 I_a=\E\psi(f_a)\le\E f_a^2=\E[\chi_a(X)f_a]=\langle c_a,z_a\rangle\le\|z_a\|_2 .
\]
On the input cube translation by $h$ multiplies the $a$th character by $(-1)^{a\cdot h}$. Applying Parseval to each difference $(\phi_J(x)-\phi_J(x\oplus h))/2$ now yields
\[
 \sum_{a\cdot h=1}\|z_a\|_2^2
 =\sum_{J\in\A}\!\Pr[\phi_J(X)\ne\phi_J(X\oplus h)]
 \le\sum_{J\in\A}\!\sum_{i\in J}p_i(h).
\]
The last step holds because a product can change only if a factor changes. Precisely $M/2$ characters change sign. Their total gain deficit is at most $N(1-U)$. Apply Jensen's inequality to the squares of their nonnegative gains.
\end{proof}
\noindent With randomization, condition on the common tape before and after the update. Revealing it can only increase each gain. Averaging the first bound and applying Jensen gives the same inequality for the mean costs and unrevealed gains. A rule that chooses different representations after every update is outside this model.

\section{A sharp joint law for partitioned memory}\label{sec:banks}
Partition the record in advance into $B$ banks with $s_i$ bits in bank $i$. Each question may read at most one bit per bank. Bank order and addresses may depend on previous reads. This resembles the single-request array problem of Nassar and Yaakobi~\cite[Theorem~16(a,c)]{arraycodes}, whose equal-column counting bounds and block construction already yield the corresponding divisible storage formula in that setting. We examine arbitrary binary encoders, adaptive trees, predictive loss and the cost of maintaining a fixed map.

Each allowed address set chooses either one bit or no bit from each bank, so $D=\prod_i(s_i+1)$. In particular,
\begin{equation}\label{eq:bankcount}
\begin{gathered} U\le\min\left(1,\frac{D-1}{M-1}\right),\colspace{}
 \sum_i\frac{\E \Delta_i(h)}{s_i+1}
 \ge\frac{M}{2D}\left[1-\frac{2N}{M}(1-U)\right]_+^2 ,\end{gathered}
\end{equation}
where $\Delta_i(h)$ denotes the number of changed bits in bank $i$. Indeed, each slot of bank $i$ belongs to $D/(s_i+1)$ sets. Apply Theorems~\ref{thm:coverage} and~\ref{thm:update}.

\begin{theorem}[Storage, construction and maintenance]\label{thm:bank}
Let $B$ divide $n$ and put $\ell=n/B$. For perfect prediction the minimum total storage is
\[
 S_0=B(2^\ell-1).
\]
At that storage, a Boolean build circuit with one bit per gate output, free fan-out, constants and input wires needs at least $S_0-n$ gates. Every pair of distinct inputs differs in exactly $2^{\ell-1}$ stored positions in at least one bank. Consequently a single input flip costs at least $2^{\ell-1}$ changed bits. All three minima are simultaneously attained for every input and flip by a single layout.
\end{theorem}
\begin{proof}
Perfect prediction requires $M\le D\le(1+s/B)^B$ by~\eqref{eq:bankcount} and arithmetic--geometric mean. Thus $s\ge S_0$ and equality forces $s_i=2^\ell-1$ for all $i$, with $D=M$.

At equality let $Z$ be the square matrix whose rows are the $\phi_J$ and whose columns correspond to inputs. Let $H$ be the Walsh sign matrix including the constant. The proof of Theorem~\ref{thm:update} gives $H=CZ$, since every posterior mean is its true sign on every input. The constant row uses the empty product. Each row of $C$ has norm at most one. As $H H^\top=M I$, Hadamard's determinant inequality gives
\[
 M^{M/2}=|\det H|=|\det C|\,|\det Z|\le 1\cdot M^{M/2}.
\]
Thus equality holds for the columns of $Z$, which are pairwise orthogonal. At distinct $x,x'$ their inner product factors into a product over banks,
\[
 0=\prod_{i=1}^B\big(1+s_i-2\Delta_i(x,x')\big),
\]
by summing over the skip option and the individual signs in each bank. Some factor vanishes, proving the asserted pointwise distance.
\par\smallskip
Nonsingularity of $Z$ implies that all singleton signs are distinct and nonconstant. At most $n$ of their corresponding bits can be original input wires. Each remaining distinct function needs a separate gate output, giving the claimed build bound.

Split the input into $B$ groups of $\ell$ bits. Store every nonempty parity in each group, using its mask as the address. A local mask of zero needs no read. XOR the retrieved bits to obtain the answer. To build a nonsingleton parity, remove one index and XOR its bit with the parity of the remaining mask, already formed in increasing order of mask weight. This uses one gate per nonsingleton and attains $S_0-n$. A flipped bit belongs to exactly $2^{\ell-1}$ masks, all in the same bank. Flipping those bits attains the maintenance bound.
\end{proof}

\begin{corollary}[Classification at simultaneous equality]\label{cor:class}
At minimum storage with perfect prediction, if every single input flip changes precisely $2^{\ell-1}$ bits in total, the record consists of all nonempty local parities of an equal partition of the input, up to reordering and complementing individual outputs.
\end{corollary}
\begin{proof}
Each edge of the input cube changes exactly one bank by Theorem~\ref{thm:bank}. Color it by that bank. On a square a color cannot occur just once, because each bank must return to its initial value. If two colors occur twice each, they alternate. Otherwise two consecutive changes of the same bank would return it to its starting value with all other banks unchanged, contradicting injectivity at opposite vertices. Thus opposite edges have the same color. By moving across squares all edges parallel to a given coordinate have one color.

Bank $i$ therefore depends only on its assigned $k_i$ input coordinates. Holding all others fixed, the $2^{k_i}$ local sign vectors with a leading one are mutually orthogonal by the distance assertion. Thus $2^{k_i}\le 2^\ell$. Since $\sum_i k_i=n$, equality holds in every group. Now fix the other groups and request any nonempty parity of this group. Before reading its bank the tree has no information about this group. It must select one fixed bit there, and all subsequent steps are functions of that bit for the fixed other groups. The parity is nonconstant, so this bit equals the parity or its complement. Distinct nonempty parities require distinct slots. They exhaust the bank.
\end{proof}

\subsection{A finite separation}
For $n=4{,}096$ and $s=2^{24}$ bits, $255$ banks give $D\le65{,}794^{254}\cdot65{,}795$. Indeed, transferring one bit from a larger bank to a smaller one increases the product whenever sizes differ by at least two. Fewer banks can be padded with empty banks. Thus $U<0.000042$. With $256$ banks, $\ell=16$ gives perfect prediction using $16{,}776{,}960$ bits, $16{,}772{,}864$ build XORs and $32{,}768$ changed bits per flip. The spare $256$ slots can hold zeros for direct mask indexing. Hence $256$ is the minimum bank count for $99\%$ gain. At the unpadded balanced sizes even $U\ge0.99$ forces at least $2^{15}(0.98)^2$ changes on average for each fixed flip by~\eqref{eq:bankcount}. These are bit counts. The $234$-probe result places no bank restriction.

\section{A law for the fraction of predictive gain}\label{sec:law}
We now vary the experiment with $n$. Return to $s_n$ bits, unrestricted preprocessing and at most $t_n$ query-first probes, with no bank constraint. The counting argument gives a threshold beyond the parity model when a product representation is available.

All logarithms are base two. Suppress the dependence of the experiment on $n$. A question $a$ belongs to a subset of $\mathcal B^n$ for a fixed finite alphabet $\mathcal B$. Its weight is $w_a$ and the random question is independent of $X$ and the vector of potential answers. Each $Y_a\in\{-1,1\}$ is fair. Assume
\begin{equation}\label{eq:product}
\begin{gathered} \E[Y_a\mid X]=\eta_a f_a(X),\quad
 f_a(X)=\prod_{i=1}^n b_{i,a_i}(X),\colspace{} b_{i,u}(X)\in\{-1,1\},\quad |\eta_a|\le1 .\end{gathered}
\end{equation}
The factors may depend on all of $X$. Only the coordinate of the question is local. Write
$\psi(u)=1-h_2((1+u)/2)$, where $h_2$ is binary entropy. The unrestricted reduction in posterior log loss on question $a$ is $\psi(\eta_a)$. Define
\begin{equation}\label{eq:value}
\begin{gathered} v_a=w_a\psi(\eta_a),\qquad \U=\sum_a v_a>0,\colspace{}
 \pi_n(a)=v_a/\U,\qquad \Gamma_n=U_n^*/\U .\end{gathered}
\end{equation}
Extend $\pi_n$ by zero to the entire alphabet. Here $U_n^*$ maximizes $\sum_a w_a I(Y_a;V_a)$ over allowed encodings and transcripts $V_a$, using posterior predictions. This identity follows by subtracting the posterior entropy from the prior entropy. Each conditional log risk is minimized by the true posterior since the excess is a nonnegative relative entropy. Data processing gives $0\le\Gamma_n\le1$.

\notehead{Two assumptions.} On the positive-value questions define
\[
 \Lambda_n=\left\|\big(\E f_a(X)f_{a'}(X)\big)_{a,a'}\right\|_{\rm op}.
\]
Assume $\log\Lambda_n=o(n)$. Orthogonality gives $\Lambda_n=1$. Also assume that there exists a stationary process $(A_i)_{i\ge1}$ on $\mathcal B$ with law $P$ such that $\|\pi_n-\Pn\|_{\TV}\to0$, where total variation is the supremum over events. By the stationary Shannon--McMillan--Breiman theorem~\cite[Sec.~4]{barron},
\[
 -n^{-1}\log \Pn(A_1^n)\longrightarrow \Ent
 \quad\text{almost surely}.
\]
The random variable $\Ent$ is shift invariant. In the ergodic case it is the entropy rate $h$.

\begin{theorem}[Access threshold]\label{th:main}
Let $1\le t_n\le s_n$, $t_n=o(n)$ and $R_n=(t_n/n)\log(s_n/t_n)$. If $R_n\to R<\infty$, then
\begin{equation}\label{eq:result}
 \boxed{\displaystyle
 P(\Ent<R)\ \le\ \liminf_n\Gamma_n
 \ \le\ \limsup_n\Gamma_n\ \le\ P(\Ent\le R).}
\end{equation}
For an ergodic source $\limsup R_n<h$ implies $\Gamma_n\to0$, while $\liminf R_n>h$ implies $\Gamma_n\to1$. The latter conclusion permits $R_n\to\infty$.
\end{theorem}

For example, if the limiting source selects one of two stationary ergodic laws once, with probabilities $\lambda,1-\lambda$ and entropy rates $h_1<R<h_2$, the limiting fraction is $\lambda$. In this example the mean entropy rate alone would hide the two different thresholds.

\subsection{The minimum storage rate}
For fixed $0<\gamma<1$ and a prescribed $1\le t_n=o(n)$, let $s_n^*(\gamma)$ be the least storage, padded to at least $t_n$, that retains a fraction $\gamma$ or more. In the ergodic case,
\[
 \lim_n\frac{t_n}{n}\log\frac{s_n^*(\gamma)}{t_n}=h.
\]
Indeed, a subsequence strictly below $h$ by a fixed margin would contradict the converse. For every $r>h$, the choice $s_n=\lceil t_n2^{rn/t_n}\rceil$ eventually suffices by achievability. Let $r\downarrow h$.

\section{Converse for arbitrary adaptive reads}
Fix $n$ and abbreviate $s=s_n$, $t=t_n$. For a record $B=(B_1,\ldots,B_s)$ with entries in $\{0,1\}$ put
\[
\begin{gathered} d=\sum_{j=1}^t\binom sj,\colspace{}
 \V=\Span\left\{\prod_{i\in J} B_i-\E\prod_{i\in J}B_i:
                     1\le |J|\le t\right\}\subset L^2(P_X).\end{gathered}
\]
We use only positive-value questions below. For these, $\eta_a\ne0$ and $f_a$ has mean zero.

\begin{lemma}[Finite converse]\label{lem:conv}
For any $\tau>0$, the optimal gain fraction satisfies
\begin{equation}\label{eq:finite}
 \Gamma_n\le
 P\big\{\Pn(A_1^n)>\tau\big\}
 +\|\pi_n-\Pn\|_{\TV}+\tau d\Lambda_n .
\end{equation}
\end{lemma}
\begin{proof}
First fix all independent random tapes. Each leaf indicator is a product of at most $t$ literals $B_i$ or $1-B_i$, since a repeated read can be eliminated. Expanding and centering places it in $\V$. This holds for every question with the same $\V$, including adaptive choices of addresses. Thus $\E[f_a\mid V_a]$ is the projection onto a transcript space whose centered part lies in $\V$. Its squared norm is at most
$e_a=\|P_\V f_a\|_2^2\le1$.

The series
\[
 \psi(u)=\frac1{\ln 2}\sum_{j\ge1}\frac{u^{2j}}{2j(2j-1)}
\]
follows by integrating the derivative and taking limits at $\pm1$. Positivity gives $\psi(\eta z)\le z^2\psi(\eta)$ for $|z|\le1$. By conditioning on the transcript,
\[
 I(Y_a;V_a)=\E\psi(\eta_a\E[f_a\mid V_a])\le\psi(\eta_a)e_a .
\]
Set $e_a=0$ for inactive strings. Let $F$ have columns $f_a$ on the active set. The largest eigenvalue of $FF^*$ equals that of $F^*F$, so
$\sum_a e_a=\operatorname{tr}(P_\V FF^*)\le d\Lambda_n$.
Now $\Gamma$ for this scheme is at most $\sum_a\pi_n(a)e_a$. Replacing $\pi_n$ with $\Pn$ costs at most their total variation, since $0\le e_a\le1$. Split the latter sum at probability $\tau$. Bound the large terms by their total mass and the rest by $\tau\sum_a e_a$. This proves~\eqref{eq:finite}. Revealing independent tapes cannot hurt prediction, and the bound holds for every fixed tape. Averaging proves the randomized case.
\end{proof}

\notehead{Upper half of Theorem~\ref{th:main}.} The binomial expansion at $t/s\le1$ gives $d\le(s/t)^t(1+t/s)^s\le(es/t)^t$. Therefore $n^{-1}\log(d\Lambda_n)\le R_n+o(1)$. Choose $\tau=2^{-n(R+\epsilon)}$ for fixed $\epsilon>0$. The last two terms of~\eqref{eq:finite} vanish. Almost sure convergence bounds the upper limit of the first by $P(\Ent\le R+\epsilon)$. Let $\epsilon\downarrow0$. The same proof with $\limsup R_n$ in place of $R$ yields the ergodic converse.

\subsection{Preparing a universal dictionary}\label{sec:dictionary}
We give the short source-coding argument used in the construction. Enumerate all strictly positive rational finite-order Markov transition tables on $\mathcal B$, with uniform initial words of the specified order, marginalized to the required length for shorter strings. Let $Q_\ell$ mix the first $\ell$ induced length-$\ell$ laws equally. Then
\[
\begin{gathered} \ell^{-1}D(P_{1:\ell}\Vert Q_\ell)\to0,\colspace{}
 -\ell^{-1}\log Q_\ell(A_1^\ell)\to\Ent\quad\text{in probability}.\end{gathered}
\]
Indeed, any fixed order-$j$ table eventually costs at most $\log\ell$ extra bits in the mixture. By stationarity its expected per-letter negative log likelihood tends to its conditional cross entropy. Rational tables approximate the true $j$-step conditional law in cross entropy arbitrarily closely on the finitely many positive-probability contexts. The resulting infimum is $H(A_{j+1}\mid A_1^j)$, which decreases to the entropy rate by the chain rule and stationarity. Subtract $H(A_1^\ell)/\ell$ and let $j\to\infty$ to get the divergence claim. For $Z=\log(P_{1:\ell}/Q_\ell)(A_1^\ell)$, $\E Z_- \le \sum_{u:P_{1:\ell}(u)>0}Q_\ell(u)/\ln2\le 1/\ln2$ since $\log_2^+ x\le x/\ln2$. Thus $\E|Z|=o(\ell)$, giving the second claim by the stationary theorem in Section~\ref{sec:law}.

\section{Construction by block tables}
\notehead{Lower half of Theorem~\ref{th:main}.}
Take constants $0<r<\liminf R_n$ and $0<\epsilon<1$ with $r/(1-\epsilon)<\liminf R_n$. If the latter limit inferior is zero the asserted lower bound at $R=0$ is immediate. For a block of length $\ell$ use the dictionary
\[
 \nd_\ell=\{u:Q_\ell(u)\ge2^{-r\ell}\},\qquad
 |\nd_\ell|\le2^{r\ell}.
\]
Choose a fixed integer $k\ge2$ with $(\log|\mathcal B|)/k<r$. Partition the $n$ positions into
$m=\lceil(1-\epsilon)t\rceil$ consecutive blocks with lengths differing by at most one. Their minimum length diverges since $t=o(n)$.

\subsection{Writing the record}
For each block $I$ of length $\ell$, store one sign $\prod_{i\in I} b_{i,u_i}(X)$ for every word in $\nd_\ell$, with indices aligned to $I$. A sign takes one bit. For exceptions, split $I$ into $k$ almost equal subblocks, and within each subblock store the sign for \emph{every} local word. This second table costs at most $k|\mathcal B|^{\lceil\ell/k\rceil}$ bits. Both tables together fit in $C2^{r\ell}$ bits, with $C$ independent of $n$. The total memory is at most $Cm2^{r\lceil n/m\rceil}$. Its ratio to $s$ has logarithm at most
\[
\begin{gathered} O(1)+r\,n/m-\log(s/t)
 \colwrap{}\ \le\ O(1)+\frac nt\left(\frac r{1-\epsilon}-R_n\right)\longrightarrow-\infty.\end{gathered}
\]
The dictionary depends on the alphabet, $\ell$ and $r$, but is independent of $P$. Calibration by $\eta_a$ and the factor functions in~\eqref{eq:product} still belong to the specified experiment. The memory charge includes all table values that depend on this observation.

\subsection{Reading the record}
Let $J$ count blocks whose question word lies outside its dictionary. A dictionary hit needs one probe, a miss needs $k$. The number $m+(k-1)J$ is known from the question before any probes. If it exceeds $t$, return the prior without reading. Otherwise multiply the retrieved signs. The result equals $f_a(X)$ by~\eqref{eq:product} and hence determines the entire posterior. This reader is nonadaptive and obeys the budget even on exceptions.

Set $E=\{\Ent<r\}$. Convergence in probability from Section~\ref{sec:dictionary} gives
$P(E,\ A_1^\ell\notin\nd_\ell)\to0$. Indeed, first restrict to $\Ent\le r-\delta$ and then let $\delta\downarrow0$.
By stationarity and shift invariance of $E$, this bound holds at each block position. There are only two possible lengths, both diverging, so $\E_P[J\mathbf1_E]=o(m)$. A budget failure requires $(k-1)J>\lfloor\epsilon t\rfloor$, hence $(k-1)J>\epsilon t$ by integrality. Markov's inequality gives
\[
 P(E,\ \text{budget failure})
 \le \frac{(k-1)\E_P[J\mathbf1_E]}{\epsilon t}=o(1).
\]
No independence between blocks is needed. Success therefore has $P$-probability at least $P(E)-o(1)$ and the same lower bound under $\pi_n$ by total variation. The gain fraction is exactly the $\pi_n$-mass of successes. Let $r\uparrow R$ for finite $R>0$, or choose $r>h$ in the ergodic upper regime. This proves the lower bound.\hfill$\square$

\section{Quantitative consequences and examples}
\subsection{A logarithmic correction for uniform parities}
For uniform noiseless nonempty parity questions, $f_a(x)=(-1)^{a\cdot x}$ with the dot product modulo two. These characters are orthonormal under uniform $X$ because any nonconstant character has zero mean. They factor coordinatewise. Their value law is uniform except for the zero string, a total variation change of $2^{-n}$ from fair independent letters. Thus $h=1$ and $\U=1$. For $s_n=\lceil n^c\rceil$, $c>1$, and $t_n\sim\beta n/\log n$, we have $R_n\to(c-1)\beta$, giving the critical value $\beta=1/(c-1)$.

\begin{corollary}[Minimum probes for fixed positive gain]\label{cor:second}
In this uniform noiseless model, let $t_\gamma$ be the minimum worst-case probes needed to attain gain at least $\gamma$, for any fixed $0<\gamma\le1$. With $s_n=\lceil n^c\rceil$, $c>1$, and $B=\log(s_n/n)$,
\[
 \frac{n}{t_\gamma}= B+\log B+O(1).
\]
\end{corollary}
\begin{proof}
The energy bound from Lemma~\ref{lem:conv} gives $\gamma(2^n-1)\le d\le(es_n/t_\gamma)^{t_\gamma}$. Thus $t_\gamma\to\infty$. Put $x=n/t_\gamma$. Taking logarithms and dividing by $t_\gamma$ yields $x\le B+\log x+\log e+o(1)$. This first implies $x=O(B)$ since $\log x\le x/2$ for $x\ge4$, then $x\le B+\log B+O(1)$.

Conversely, split into blocks of length at most $L=\lfloor B+\log B\rfloor$ and store every parity per block. The memory is at most $\lceil n/L\rceil 2^L\le s_n(B/L+B/n)\le s_n$ eventually, since $L-B\ge\log B-1$ and $B=O(\log n)$. This gives perfect prediction in $\lceil n/L\rceil$ probes. Hence $x\ge L-O(L^2/n)$.
\end{proof}

\noindent At the boundary the first-order rate can be insufficient. For $s_n=n^2$, both $t_n=\lceil n/\lfloor B\rfloor\rceil$ and $t_n=\lfloor n/(B+2\log B)\rfloor$ give $R_n\to1$. The former permits a full block table. The latter eventually fails every fixed $0<\gamma\le1$ by Corollary~\ref{cor:second}.

\subsection{Direct addressing for perfect recovery}
The count in Section~\ref{sec:sharp} gives a sufficient test for any fixed gain below one. For a direct table with perfect recovery, write $n=lt+b$, $0\le b<t$. With $t$ balanced blocks, omit the empty mask from each. The storage is
\[
 (t-b)(2^l-1)+b(2^{l+1}-1)=(t+b)2^l-t.
\]
For $s=n^2$ and $n=1{,}024$, $4{,}096$ and $65{,}536$, the first feasible block counts in this construction are $75$, $256$ and $3{,}234$, respectively. The dimensions of the query mask supply the addresses. These are sufficient worst-case read budgets for perfect recovery. Only the middle value was shown optimal in the one-read-per-bank model here.
\subsection{A non-parity example with a nonvanishing signal}
At each site take independent signs $L_i,R_i,T_i$, the first two fair and $\Pr(T_i=-1)=1/3$. Sites are independent and $X$ contains them all. A letter selects $L_i$, $R_i$ or $L_iR_iT_i$ with probabilities $(1/2,1/4,1/4)$ independently across sites. The answer is the product of the selected signs, flipped independently with probability $p<1/2$. Each local sign is fair and distinct local signs are orthogonal. Their triple product has mean $1/3$, impossible for three Walsh characters on a uniform binary cube. All distinct product questions remain orthogonal. Here $h=3/2$ and $\U=1-h_2(p)>0$ for every $n$.

\section{What noise changes and what the threshold omits}
\subsection{Noisy observations and uniform parity questions}
Let $W$ be uniform on the binary cube and $X=W\oplus Z$ for independent bit flips of fixed probability $0<p<1/2$, independent of $W$. The question asks for a uniform nonempty parity of $W$. Put $\rho=1-2p$. Uniformity of $W$ makes $X$ independent of $Z$. The posterior mean is $\rho^{|a|}(-1)^{a\cdot X}$ with $|a|$ the number of selected coordinates. Write $c_j=1/[(\ln2)\,2j(2j-1)]$. By~\eqref{eq:series} and the binomial formula,
\begin{equation}\label{eq:fixednoise}
 \U=\frac{\sum_{j\ge1}c_j[(1+\rho^{2j})^n-1]}{2^n-1}
 \ \sim\ \frac{1}{2\ln2}\left(\frac{1+\rho^2}{2}\right)^n .
\end{equation}
Indeed $\sum_j c_j=1$, and the numerator after its first term is bounded by $(1-c_1)(1+\rho^4)^n$, exponentially smaller than the first term. The value distribution $\pi_n$ is the mixture obtained by normalizing these terms. Conditional on term $j$, the law is a product of Bernoulli letters of parameter $\rho^{2j}/(1+\rho^{2j})$ conditioned on a nonzero string. The first mixture weight tends to one and conditioning it changes total variation by $(1+\rho^2)^{-n}$. Thus Theorem~\ref{th:main} applies with
\[
 h=h_2\left(\frac{\rho^2}{1+\rho^2}\right).
\]
Even when $\Gamma_n\to1$, the absolute gain vanishes in this example. For $p=0.1$ and $n=64$, the full gain is about $2.20\times10^{-6}$ bits per question. Substituting the typical query weight into $\psi(\rho^{n/2})$ gives only $4.53\times10^{-7}$. Equation~\eqref{eq:fixednoise} identifies the exponential rate that an absolute-error bound can miss.

\subsection{A falsification test and limits}
Give all $2^n$ equiprobable question strings the same fair answer bit $X_1$. The query entropy rate is one, but one stored bit and one probe suffice. Here $\Lambda_n=2^n$, so the spectral assumption fails. This counterexample precludes a general threshold based only on query frequencies. The cost of computing dictionary addresses and the linear-storage regime for general correlated questions remain open. The present argument provides no guarantee for language-model latency.

\section{Continuous observations with finite answers}\label{sec:cont}
Let $X$ take values in a standard Borel space. Keep finitely many questions, each with at most $k\ge2$ answer symbols. Encoders may be arbitrary measurable maps to finite binary records. Under free encoding and posterior prediction write $U^*(X;b)$ for the supremum of the gain for a fixed storage and reading budget $b$. For a finite quantizer $Z=q(X)$ define
\[
\begin{gathered} p_a(X)=P(Y_a=\cdot\mid X),\quad
 \bar p_a(Z)=\E[p_a(X)\mid Z],\colspace{}
 \delta=\sum_a w_a\E\|p_a(X)-\bar p_a(Z)\|_{\TV}.\end{gathered}
\]
For $0\le v\le1$, set $u=\min(v,1-1/k)$ and $F_k(v)=h_2(u)+u\log(k-1)$. This is a nondecreasing concave function since the derivative of the untruncated expression decreases to zero at $1-1/k$.
\begin{theorem}[A uniform quantization bound]\label{thm:cont}
For every such budget, including any fixed admissible family of decision trees,
\[
 0\le U^*(X;b)-U^*(Z;b)\le F_k(\delta).
\]
If the finite quantizers $Z_m$ generate increasing sigma fields whose union generates $\sigma(X)$ up to null sets, this difference tends to zero uniformly over the budgets.
\end{theorem}
\begin{proof}
The fine encoder can apply the quantizer. For the other direction, fix any deterministic fine scheme with record $R$. Given $Z$, simulate a record drawn from $P(R\mid Z)$ independently of the answers and run the same trees. This is allowed because all record bits are jointly drawn before the question. A deterministic scheme at least as good exists by fixing the random tape, as in Section~\ref{sec:model}.

For a fixed question $a$, on the original space couple $Y_a$ to $Y'_a$ conditionally on $X$ using the common mass of $p_a(X)$ and $\bar p_a(Z)$ at each symbol, and pair the remaining disjoint masses arbitrarily. The error probability is $\delta_a=\E\|p_a(X)-\bar p_a(Z)\|_{\TV}$. Since the conditional law of $Y'_a$ depends on $X$ only through $Z$, the pair $(Y'_a,V_a)$ has the simulated joint law of answer and transcript. The two answers have identical marginal laws.

Let $E_a$ indicate disagreement. Conditioning first on this bit gives
\[
 H(Y'_a\mid Y_a,V_a)\le H(E_a)+\delta_a\log(k-1)\le F_k(\delta_a).
\]
The same holds in reverse. By the chain rule the conditional entropies given $V_a$ differ by at most this amount. Weight by $w_a$, apply concavity and take the supremum over fine schemes. Finally bounded martingale convergence gives $L^1$ convergence of every coordinate of $\bar p_a(Z_m)$ to $p_a(X)$. Finiteness gives $\delta_m\to0$ independently of the budget.
\end{proof}
For uniform $X$ on $[0,1]$ and $P(Y=1\mid X=x)=x$, quantization into $m$ equal intervals replaces $x$ by its midpoint. Integrating absolute deviation yields $\delta=1/(4m)$. The theorem controls approximation in gain. It does not bound quantizer construction time or apply directly to differential entropy.

\subsection{Changing the observation law}
Consider two independent fair bits, three uniform nonempty
parities and two slots. Revealing only the first bit gives gain
$1/3$ at either positive read budget. Flipping both bits
independently with probability $0.12$ reverses the comparison.
By~\eqref{eq:exactnoise}, for $\rho=0.76$ the respective optima
are $2\psi(\rho)/3<1/3$ and $(2\psi(\rho)+\psi(\rho^2))/3>1/3$.
Truncating~\eqref{eq:series} at 40 terms gives intervals
$(0.313,0.315)$ and $(0.398,0.401)$ since the tail is at most
$0.76^{82}$ and $0.693<\ln2<0.694$.

Conversely, take a fair bit $Z$ and set $X=Z$.
An independent fair choice between $Y=X$ and $Y=Z$ cannot be
inferred from passive pairs. Intervening on $X$ alone to set it
to zero~\cite{pearl} gives a constant or a fair bit, hence gain
$h_2(1/4)-1/2$ about the choice. We next fix the experiment and
vary the cost of maintaining the record.

\section{The price of a fixed representation}\label{sec:newmodel}
Can a fixed map match a lottery over records by suppressing
most of its output on a subset of inputs?

Let $B,k$ be positive integers, $n=Bk$, $q=2^k$ and $M=2^n=q^B$.
The input $X$ is uniform on $\F^n$. The question is an independent
uniform nonzero mask $a$. Its required sign is
$\chi_a(X)=(-1)^{a\cdot X}$. A deterministic map stores $q-1$ bits
in each of $B$ banks. Each stored bit can depend on the entire
input. Bank order and addresses may be adaptive, with at most one
bit read per bank. There is no restriction on local computation.
Use the optimal posterior for each transcript. The gain $U$ in
bits is the expected logarithmic loss reduction. The prior loss
is one bit. Write $X^j$ for a flip at coordinate $j$ and let
\[
 C=\frac1n\sum_{j=1}^n\E\,d_{\rm Ham}(R(X),R(X^j)),\qquad
 c=\frac{2C}{q}.
\]
The cost counts physical slots that change. Section~\ref{sec:banks}
gives the reference value $c=1$ for the complete direct tables.

For $U\ge u$ denote the minimum of $c$ by $D_{B,k}(u)$ for a
fixed Boolean map, $A_{B,k}(u)$ for a fixed affine map, and
$P_{B,k}(u)$ for a public lottery over Boolean maps. In the last
case the encoder, updater and reader know the same independent
seed, unchanged across the flip. Both $C$ and $U$ are averaged
over the seed. A map may have zero gain on some installations.
The logical cost does not require an algorithm that recovers the
new record from the old one. We will also give bounds when that
requirement is imposed.

\begin{theorem}[Cost of a fixed choice]\label{thm:scale}
For each fixed $0<u<1$, if $B\to\infty$ and $k=o(\sqrt B)$, then
\[
 P_{B,k}(u)=u+o(1/k),\qquad
 D_{B,k}(u)-P_{B,k}(u)=\Theta_u(1/k).
\]
If also $k\to\infty$, then $D_{B,k}(u)\to u$ and
$A_{B,k}(u)-D_{B,k}(u)\to1-u$.
\end{theorem}
The constants in $\Theta_u$ may depend on the target. A bounded
$k$ is allowed in the first assertion. The second comparison uses
Theorem~\ref{thm:affscale} below.

\subsection{How the gap depends on the allowed loss}
\begin{theorem}[Small allowed loss]\label{thm:smallloss}
Fix $1/2<u_0<1$. Write $0<e=1-u\le1-u_0$, $H_e=e\ln(1/e)$
and $\tau_B=B^{-1/2}$. Suppose $B\to\infty$ with
\[
 \ln k=o(\sqrt B),\qquad 1+B^2 k/2^k=o(B H_e).
\]
Then
\[
\begin{gathered} D_{B,k}(u)-u=\Theta_{u_0}(H_e/k),\colspace{}
 D_{B,k}(u)-P_{B,k}(u)=\Omega_{u_0}(H_e/k).\end{gathered}
\]
If also $k\tau_B\le K_0\ln(1/e)$ for a fixed $K_0>0$, then
\[
 D_{B,k}(u)-P_{B,k}(u)=\Theta_{u_0,K_0}(H_e/k).
\]
\end{theorem}
The extra condition controls how much a lottery can save
below $u$. The fixed cost alone cannot answer that question.

\notehead{Two scales.}
For $e\ge1/B$, any fixed $\xi>0$ and $k\ge(2+\xi)\log_2 B$,
the second growth condition holds. Indeed $B H_e\ge\ln B$
eventually by concavity, and $k2^{-k}$ decreases. At $e=1/B$ even $k=\lceil\sqrt B\ln B\rceil$ satisfies the last condition.
At fixed $u>1/2$, the last condition also admits
$k$ proportional to $\sqrt B$.

Let $k=\lceil 10\log_2 B\rceil$. At fixed $u=0.99$,
the normalized advantage of the public optimum tends to zero.
Its advantage in changed physical bits grows as
$\Theta(B^{10}/\log B)$. If the allowed loss decreases to $1/B$,
the advantage in bits grows as $\Theta(B^9)$. These asymptotic
orders do not give a numerical constant for $B=256$.

\notehead{Mean budgets.}
Mixing complete and constant records in proportions $u$ and $1-u$
gives $(U,c)=(u,u)$. Two maps also suffice for the optimum.
The set of fixed maps and optimal trees is finite. Among three
positive weights one can perturb while preserving mass and gain.
Choose the direction of nonincreasing cost and move until one
weight vanishes. Iterate.

\notehead{Proof strategy.}
A nearly optimal fixed record must have substantial low-frequency
mass. We locate that mass in a set of inputs with low prediction
value and bound the cost of leaving its neighborhood.

\section{An upper bound with recovery of the input}\label{sec:newupper}
For $k=1$ or $B=1$ use the direct tables. For $k,B\ge2$
we construct an injective map. In each bank keep its $k$ singleton
parities unconditionally. Choose an initial interval of the first
word in binary order, of probability $p$. Call these inputs active.
Store every other local parity when active and zero otherwise,
including in the first bank. The input can always be recovered
from the singleton positions.

Read the requested local parities, skipping empty masks. If any
nonsingleton read outside the first bank returns one, the input is
active and the answer is known. Otherwise use the prior. Averaging over masks including zero gives certification probability
\[
 p(1-\theta^{B-1}),\qquad
 \theta=\frac12\left(1+\frac{k+1}{2^k}\right)\le7/8 .
\]
Indeed each later word has a nonempty nonsingleton mask with
probability $1-(k+1)/q$ and gives a fair answer then, independently
over words conditional on activity. Certification excludes the zero mask. Each original question has one bit of prior loss, so the same lower bound holds for the gain on nonzero masks. Using posteriors only improves the gain.
Choose $p$ by rounding $u/(1-\theta^{B-1})$ up to the next
multiple of $1/q$, allowing equality. If the ratio exceeds one,
use the complete tables.

Let $I$ be the sum over first-word bits of the probabilities that
their flips change activity. Compare first with the update at
fixed initial activity, then change the activity at the new input.
The first step changes $q/2$ slots when active and one when inactive.
The second changes at most $Bq$ slots per crossing, giving
\[
                 c\le p+2(1-p)/q+2I/k.
\]
For bit $i$ in decreasing significance, a crossing requires the
first $i-1$ digits to match the threshold. Its probability is
also at most $2(1-p)$, by invariance under the flip. Thus $I\le2$
and, for $r=1-p>0$,
\[
 I\le\sum_{i\ge1}\min(2^{1-i},2r)
       \le 2r(\lceil\log_2(1/r)\rceil+1).
\]
At $r=0$ the influence is zero. For fixed $u$ this proves the
upper estimate $u+O(1/k)$ in Theorem~\ref{thm:scale}.
For Theorem~\ref{thm:smallloss} we have $BH_e\to\infty$ and
$Bk/q=o(H_e)$. Thus $p-u\le q^{-1}+2(7/8)^{B-1}=o(H_e/k)$.
The same bound holds if the rounding calls for complete tables.
For $0<r\le e\le1/2$,
\[
 r(\lceil\log_2(1/r)\rceil+1)
 \le r\log_2(4/r)\le e\log_2(4/e)\le3H_e/\ln2 .
\]
The middle inequality uses the positive derivative of
$x\ln(4/x)$ on this interval. This proves the upper order
without a monotonicity assumption on $x\ln(1/x)$.

\section{A spectral bound uniform in the word length}\label{sec:newspectrum}
Fix a deterministic record with $U\ge u$ and put $e=1-u$.
Work in the real vector space of address tuples. Include one
skip with constant sign $+1$ in each bank. For an input $x$ let
$v_x$ be the tensor product of its $B$ vectors of $q$ signs
divided locally by $\sqrt q$. The $M$ coordinates of $v_x$ are
products $\phi_J(x)/\sqrt M$. Define
\[
\begin{gathered} h_x=(\chi_a(x)/\sqrt M)_a,\quad
 f_x=(\mu_a(x)/\sqrt M)_a,\colspace{}
 \gamma_x=\langle h_x,f_x\rangle,\end{gathered}
\]
where $\mu_a$ is the posterior mean of the requested sign and
$\mu_0=1$. The $h_x$ form an orthonormal basis. By the formal tree
expansion in Theorem~\ref{thm:update}, $f_x=L v_x$ with every
row of $L$ of norm at most one. In particular
\[
\begin{gathered} \|L\|_{\rm F}\le\sqrt M,\qquad |\gamma_x|\le1,\colspace{}
 \E\gamma_X=\E\|f_X\|^2\ge[1+(M-1)u]/M\ge u .\end{gathered}
\]
Here the zero mask is present only in the auxiliary average.
Write $\widehat v_a=\E\chi_a(X)v_X$ and $\nu_a=\|\widehat v_a\|^2$.
Parseval makes $\nu$ a probability measure.

For two inputs let $p_i$ be the fraction of padded slots in
bank $i$ that change. Write $d=\sum_i p_i$ and let $D$ be the
probability that an odd number of changes are selected by a
uniform tuple. The function $d$ is a pseudometric. Write
$\pi=d-D\ge0$ and $\Pi=\sum_{j=1}^n\E\,\pi(X,X^j)$. Then
\begin{equation}\label{eq:newcost}
       \frac{nC}{q}=\frac{nc}{2}=\E_\nu |a|+\Pi .
\end{equation}
Indeed $\sum_j\E d(X,X^j)=nC/q$. The mean of
$\|v_X-v_{X^j}\|^2/4$ is the mean of $D(X,X^j)$, and equals
$\sum_{a:a_j=1}\nu_a$ by orthogonality. The excess $\Pi$ is
essential because the product detects only the parity of changes.

\notehead{A rank estimate.}
Let $P$ be a fixed orthogonal projection of rank at most $\xi M$,
and let $Q$ project onto $L(\operatorname{im}P)$. For every
weight $0\le b_x\le1$,
\begin{equation}\label{eq:newweight}
 \E[b_X\gamma_X]\le\sqrt\xi+
       \left(\E b_X^2\|(I-P)v_X\|^2\right)^{1/2}.
\end{equation}
The $Qh_X$ term costs at most $\sqrt{\E\|Qh_X\|^2}\le\sqrt\xi$.
For the rest use $(I-Q)LP=0$ and Frobenius Cauchy--Schwarz against
$L$. The squared norm of $\sum_x b_x h_x[(I-P)v_x]^\top$ is the
sum of squared residuals with weights $b_x^2$, by orthogonality.
Left multiplication by $I-Q$ can only reduce it.

\subsection{From a low-dimensional subspace to a common projection}
For a subspace $W$ let $W^{[d]}$ be the span of its images under
operators acting on at most $d$ tensor factors, using arbitrary
local matrices and identities elsewhere. Then
\[
\begin{gathered} \dim W^{[d]}\le R_d\dim W,\colspace{}
 R_d=\sum_{j=0}^d\binom Bj q^{2j}\le(1+Bq^2)^d .\end{gathered}
\]
Use local matrix units. The last bound follows by expanding the
power and comparing coefficients for $0\le j\le d\le B$.
Write $\alpha_x=\|P_Wv_x\|^2$. For $B\ge2$ and $0\le d\le B$,
\begin{equation}\label{eq:newfilter}
 \|(I-P_{W^{[d]}})\alpha_x v_x\|\le2\exp(-2d/\sqrt B).
\end{equation}
To see this, sum the $B$ commuting local projections onto the
orthogonal complements of the local factors of $v_x$, obtaining
$N_x$ with spectrum in $\{0,\ldots,B\}$. Its kernel is the line
through $v_x$. Apply to $P_Wv_x$ the polynomial
\[
 p(t)=T_d((B+1-2t)/(B-1))/T_d((B+1)/(B-1)).
\]
Here $T_d(\cos z)=\cos(dz)$ and $T_d(\cosh z)=\cosh(dz)$ by
the same recurrence. The polynomial is one at zero, and its
absolute value on $[1,B]$ is at most $2\exp(-2d/\sqrt B)$ since
$\ln((\sqrt B+1)/(\sqrt B-1))\ge 2/\sqrt B$. Its output belongs
to $W^{[d]}$ and has kernel component $\alpha_x v_x$.
This proves~\eqref{eq:newfilter}.

Given a mask set $E$ take $W=\Span\{\widehat v_a:a\in E\}$.
Parseval gives $\nu(E)\le\E\alpha_X$. Apply~\eqref{eq:newweight}
with $b=\alpha$, $P=P_{W^{[d]}}$ and use $1-\gamma_X\ge0$.
This gives the useful estimate
\begin{equation}\label{eq:newtail}
 \nu(E)\le e+\sqrt{|E|R_d/M}+2\exp(-2d/\sqrt B).
\end{equation}
The choice of $W$ may depend on the entire record. The projection
is the same for all inputs.
For $E=\{|a|<n/2-z\}$ and $z\ge0$,
$|E|/M\le\exp(-2z^2/n)$. Indeed a centered fair bit has moment
generating function $\cosh(t/2)\le\exp(t^2/8)$. Multiply over
coordinates and optimize the exponential bound at $t=4z/n$.

\subsection{Integrating the rank estimates}
Let $L_0=\ln(1+Bq^2)$ and
\[
 b_{B,k}=B^{-1/4}\sqrt{1+(\ln B)/k}.
\]
For $0\le z\le n/2$ take $d=\lfloor z^2/(nL_0)\rfloor$,
which lies between zero and $B$ since $L_0\ge2k\ln2$. For
$\Gamma(a)=n/2-|a|$,~\eqref{eq:newtail} yields
\[
\begin{gathered} \nu\{\Gamma>z\}\le e+\exp(-z^2/(2n))
   \colwrap{}+2\exp(2/\sqrt B)\exp(-2z^2/(nL_0\sqrt B)).\end{gathered}
\]
Integrating both errors up to infinity gives the bound
$\sqrt{\pi n/2}+\exp(2/\sqrt B)\sqrt{\pi nL_0\sqrt B/2}$
which is $O(nb_{B,k})$.
Here and below the symbol $\pi$ in a Gaussian integral denotes
the circle constant. For any fixed $0<a<1/2$, the error at
$z=an$ is $o(n^{-j})$ for every fixed $j>0$ when
$\ln k=o(\sqrt B)$. Indeed $\sqrt B\,k/(k+\ln B)$ dominates
$\ln n$ in this range, by separating $k<\ln B$ and $k\ge\ln B$.

Put
\[
 E_0=\{a:|a|<n/16\},\qquad m=\nu(E_0).
\]
For $7n/16\le z\le n/2$ we can also bound the tail by $m$.
Integrating the better bound on this last interval gives
\begin{equation}\label{eq:newbroad}
 \E_\nu |a|\ \ge\
      nu/2+(n/16)(e-m)_+-O(nb_{B,k}).
\end{equation}
Indeed $\E_\nu\Gamma\le \int_0^{n/2}\nu\{\Gamma>z\}\,\dd z$.
By~\eqref{eq:newcost} we have $c\ge u-O(b_{B,k})$.
The error is independent of $u$. Apply this bound to each seed
at its actual posterior gain and average to obtain
\begin{equation}\label{eq:pubbroad}
             u-O(b_{B,k})\le P_{B,k}(u)\le u .
\end{equation}
Here the exponent $1/4$ comes from integrating a spectral
tail of width $\sqrt{n L_0\sqrt B}$. The factor $\sqrt B$ in
the squared width is the degree scale of the Chebyshev filter.
Comparing $b_{B,k}$ to $1/k$ would give only $k=o(B^{1/4})$.
There is no corresponding converse at $B^{1/4}$.
Section~\ref{sec:medium} improves this estimate by controlling
the costs of individual addresses.

\section{A neighborhood of inputs with low scores}\label{sec:newmetric}
In this section assume $\ln k=o(\sqrt B)$.
With $W=\Span\{\widehat v_a:a\in E_0\}$ and
$\alpha_x=\|P_Wv_x\|^2$, define
\[
\begin{gathered} \eta=n^{-3},\quad T=\{x:\alpha_x\ge\eta\},\quad t=\Pr(T),
 \colspace{} K=2^{-18} B,\quad S=\{y:d(y,T)<K\}.\end{gathered}
\]
The distance is the minimum of $d(y,x)$ over $x\in T$, with
infinite distance to the empty set. The notation
$\E_A Z=\E[\bone_A Z]$ includes the indicator.

\begin{lemma}[A common subspace for neighbors]\label{lem:newneigh}
For all sufficiently large $B$,
\[
 m\le t+\eta,\qquad
 |\E_T\gamma_X|,\ |\E_S\gamma_X|\le\eta,\qquad
 t\le\Pr(S)\le e+\eta .
\]
\end{lemma}
\begin{proof}
The first bound follows from $m\le\E\alpha_X\le t+\eta$ by Parseval. Set $l=\lfloor B/32\rfloor$.
The subspace $W^{[2l]}$ has dimension at most
\[
 2^{n h_2(1/16)} 2^{B h_2(1/16)} q^{B/8}\le 2^{0.81n}.
\]
The binomial estimate follows by bounding a lower tail count by
$(1+x)^m/x^{m/16}$ for a cube of dimension $m$ with $x=1/15$.
Use $h_2(1/16)<0.34$, equivalently $2^{1464}<15^{375}$ after clearing the logarithms. For $x\in T$ the distance of $v_x$ to
$W^{[l]}$ is at most $2\eta^{-1}\exp(-2l/\sqrt B)$ by
\eqref{eq:newfilter}.

For $d(x,y)<K$, rotate each local factor of $v_x$ to that of
$v_y$. Their inner product is $1-2p_i$. The plane rotation $U_i$
has $\|U_i-I\|_{\rm op}=2\sqrt{p_i}$, by the chord length on
the unit circle. Equal factors require only the identity, and
the common skip rules out antipodal factors. Expand
$U=\bigotimes_i[I+(U_i-I)]$ and retain the terms using at most
$l$ differences, giving $V$. The operator norm error is at most
\[
 \sum_{j>l}\frac{(2\sum_i\sqrt{p_i})^j}{j!}
 \le\sum_{j>l}\left(\frac{2\exp(1)\sqrt{BK}}{j}\right)^j
 \le 2^{-l}.
\]
The first bound expands a power of a sum. For the last one use
$j>B/32$ and $2\exp(1)\cdot32/512<1/2$.

Fix $y\in S$ and take $x\in T$ with $d(x,y)<K$. Since
$VP_{W^{[l]}}v_x\in W^{[2l]}$, orthogonality of $U$ and the norm
error imply that the distance to this space is at most
$2\eta^{-1}\exp(-2l/\sqrt B)+2^{-l}=o(\eta)$ for $v_y$.
Use~\eqref{eq:newweight}, also valid with an absolute value on
the left by the same proof, with the two indicator weights.
The rank term is $o(\eta)$. Finally
$u\le\E\gamma_X\le1-\Pr(S)+\eta$.
\end{proof}
\subsection{Paying for the edge boundary}
Put $F(x)=(K-d(x,T))_+$, with value zero for empty $T$, and
$s=\Pr(S)$. Whenever $t>0$, for $K\ge2$,
\begin{equation}\label{eq:newboundary}
 K^2t\ln(1/s)\le2n(s-t)+(K+2)\Pi .
\end{equation}
To prove it, write $\operatorname{Ent}(Z)=\E[Z\ln(Z/\E Z)]$ for
$Z\ge0$, with the continuous convention at zero. By Jensen on
$S$, $\operatorname{Ent}(F^2)\ge\E F^2\ln(1/s)$.
For two equally likely nonnegative values $a,b$, the entropy of
their squares is at most
$(a^2-b^2)^2/[2(a^2+b^2)]\le(a-b)^2$, using $\ln x\le x-1$.
Entropy on independent bits is at most the sum of the expected
one-bit entropies. Indeed separate the last coordinate using
$\operatorname{Ent}(Z)=\E\operatorname{Ent}_{n}(Z)+
\operatorname{Ent}(\E_n Z)$ and iterate. Each averaging step
decreases the remaining conditional entropies by convexity of
the two-value entropy in its two arguments, from the log-sum
inequality. This proves
$\operatorname{Ent}(F^2)\le\sum_j\E(F(X)-F(X^j))^2$.

Along an edge let $b=|\Delta F|$. Then $b\le K$ and
$b\le d=D+\pi\le1+\pi$. Thus $b^2\le1+(K+1)\pi$.
Unless an endpoint is in $S\setminus T$, a nonzero difference
must equal $K$. In that case $\pi\ge K-1$ and
$K^2\le(K+2)\pi$. Summing and using invariance under flips
proves~\eqref{eq:newboundary}.

\section{A uniform estimate from the costs of individual slots}\label{sec:medium}
The rank bound is sharp enough away from the center.
We will instead compare two laws on the address tuples. To control
the cost of changing this law we first remove expensive slots, then
estimate the signed spectral shift caused by their removal.

\begin{lemma}[All gain levels]\label{lem:medium}
Suppose $B\to\infty$, $k\ge2\log_2 B$.
Put $\tau=B^{-1/2}$. Uniformly over fixed records of
gain at least $u\in[0,1]$,
\[
 c\ge u-O(\tau).
\]
For $u\ge\tau$ and $c\le u+1$ put $\Delta=(c-u)_+$. Then for an absolute $C_*>0$, with the original
$m,\Pi$ of Sections~\ref{sec:newspectrum}--\ref{sec:newmetric},
\[
             c/2+C_*\Delta\ge u/2+(e-m)/32+\Pi/n-O(\tau).
\]
\end{lemma}

\noindent\emph{Proof.}
Only the second assertion needs proof. In each bank $i$ the padded
address $J_i$ is uniform, independently across banks. For each
slot let $w_i(J_i)$ be its total influence divided by $k$, namely
$k^{-1}\sum_j\Pr\{R_{i,J_i}(X)\ne R_{i,J_i}(X^j)\}$ at fixed address.
The skip has weight zero.
Thus $\sum_i\E w_i/B=c/2\le1$. For $a>0$ write
\[
\begin{gathered} F(a)=B^{-1}\sum_i\E[w_i\bone_{\{w_i>a\}}],
 \colspace{} p(a)=B^{-1}\sum_i\Pr(w_i>a)\le F(a)/a .\end{gathered}
\]
Deleting the slots of weight above $a$ means setting their signs
to $+1$. The resulting product vectors $V_x$ cost $c/2-F(a)$
in half-normalized units. Their uniform products are written
$\phi'_J$. The case $a=\infty$ leaves the record unchanged.
All trees, scores $\gamma_x$ and the matrix $L$ continue to refer
to the original record.

\notehead{Two rank estimates after deletion.}
Write $z_\alpha=1/2-|\alpha|/n$, $\eta=B^{-8}$,
$\nu'_\alpha=\|\widehat V_\alpha\|^2$ and
$m'=\nu'(E_0)$, where $E_0=\{\alpha:|\alpha|<n/16\}$.
For any fixed $0<d<1/8$ and all sufficiently large constant
cutoffs $a_0(d)$ the following estimates hold for $a\ge a_0(d)$.
Form $W=\Span\{\widehat V_\alpha:\alpha\in E_0\}$ and
$T=\{x:\|P_W V_x\|^2\ge\eta\}$. With $t=\Pr(T)$,
\[
 \nu'\{z_\alpha>d\}\le e+\eta,\quad
 |\E_T\gamma_X|\le\eta,\qquad
 m'-\eta\le t\le e+\eta .
\]

\subsection{Recovering removed factors and centering the cost}
To verify these estimates take either $E=E_0$ or $E=\{z_\alpha>d\}$
and $W_E=\Span\{\widehat V_\alpha:\alpha\in E\}$. Its dimension
is at most $M\exp(-2d^2 n)$. Fix $\rho>0$ sufficiently small
depending only on $d$ and put $l=\lfloor\rho B\rfloor$.
Then $W_E^{[2l]}$ has relative dimension at most $\exp(-d^2 n)$
by the bound on $R_{2l}$ and $\ln(1+Bq^2)=O(k)$. By
\eqref{eq:newfilter}, where the squared projection of $V_x$
on $W_E$ is at least $\eta$, the distance from $V_x$ to
$W_E^{[l]}$ is at most $2\eta^{-1}\exp(-2l/\sqrt B)=o(\eta)$.

To recover $v_x$ multiply by a diagonal sign matrix $D_x$,
the tensor product of the removed sign factors. Expand each as
identity plus a difference supported on removed addresses.
Retain terms with at most $l$ differences, then multiply on the
left by the diagonal indicator of tuples having at most $l$
removed addresses. This last projection is common to all $x$.
The resulting operator has norm at most one, as it equals the
projected $D_x$ exactly. Its image of $W_E^{[l]}$ lies in the
same projection of $W_E^{[2l]}$. The discarded squared norm on
$V_x$ is the probability of more than $l$ removed addresses.
This is at most $\exp(-l+2B/a)$ by the exponential moment at
one and $p(a)\le1/a$. Take $a_0>4/\rho$. Thus the original vectors
on the indicated inputs are within $o(\eta)$ of a common space
of exponentially small relative dimension. Apply
\eqref{eq:newweight} to their indicator and use
$\nu'(E)\le\E\|P_{W_E}V_X\|^2$. Both the score error and the
omitted squared projection are needed here. For the tail
estimate one may use the threshold $\eta/2$ instead of $\eta$,
so their sum is at most $\eta$.

\notehead{A fixed polynomial.}
Set $b=1/100$ and choose the integer $N$ so large that
\[
 h(z)=(z+200z^2)(1-z^2)^N,\qquad
 \max_{|z|\le1/2}|h(z)|\le10^{-4}.
\]
This is possible by splitting off a neighborhood of zero.
For $z\le0$ we have $h(z)\ge bz/(b-z)$, since
$bz/(b-z)=z+z^2/(b-z)$ and a negative prefactor increases
upon multiplication. By Taylor expansion at zero the same
bound holds up to some $d\in(0,b)$, fixed henceforth.

\subsection{A comparison on the complement}
Write $G=T^c$, $g=1-t$, $Z=\bone_G V$, $Y=\bone_T V$ and
\[
\begin{gathered} \epsilon=\eta+\sqrt{B/q},\qquad A=e-m'+3\epsilon,\colspace{}
 H_J=\sum_\alpha h(z_\alpha)
       \big|\widehat{\bone_G\phi'_J}(\alpha)\big|^2 .\end{gathered}
\]
We have $A\ge0$, $u-\eta\le g\le u+A$ and $t-m'\le A$.
For $z=z_\alpha\le d$, completing the square gives
\[
 z\|\widehat V_\alpha\|^2
 \le h(z)\|\widehat Z_\alpha\|^2+b\|\widehat Y_\alpha\|^2.
\]
For $z>d$ outside $E_0$ add $(7/16)\|\widehat V_\alpha\|^2$
on the right. On $E_0$ add instead
$(1/2-b)\|\widehat V_\alpha\|^2+
2b\langle\widehat V_\alpha,\widehat Z_\alpha\rangle$,
using $\widehat Y=\widehat V-\widehat Z$. The sum of these
inner products on $E_0$ has magnitude at most $\sqrt\eta$ by
Parseval and $\|P_W Z_x\|\le\sqrt\eta$. Summation gives
\begin{align}
 \E_{\nu'} z_\alpha
 &\le \E H_J+bt+(7/16)(e+\eta-m')\notag\\ &\quad +(1/2-b)m'+2b\sqrt\eta
 \notag\\
 &\le e/2-(1/16-b)A+\E H_J+O(\tau).\label{eq:mediumcenter}
\end{align}
Here $\epsilon+\sqrt\eta=O(\tau)$.

\notehead{Selecting tuples.}
For each uniform mask $\alpha$ including zero choose a sign and a
full tuple maximizing signed correlation of its \emph{original}
product with $\chi_\alpha$ on $G$, using the unnormalized average
$\E_G$. If the maximum is below $g/2$, replace this tuple by an
independent uniform padded tuple, choosing its better sign.
The full-column absolute row sums of $L$ are at most one, by
expanding the depth-$B$ paths. The other columns contribute
at most $\sqrt{B/q}$ to the mean score on $G$ by
Cauchy--Schwarz and $\E\|L^\top h_X\|^2\le1$. Therefore the
average deficit from $g$ before replacement is at most
$e-t+\epsilon\le A$. Replacement at most doubles each deficit.
The selected law $\sigma$ of $J$ has density at most
$1+4/g$ relative to uniform, since for each tuple the sum over
masks of squared correlations on $G$ is $g$ by Parseval.
As $g\ge u/2$ eventually, its relative entropy in nats is at most $R=\ln(10/u)$.

\subsection{How the removed addresses affect the selected law}
Fix a sufficiently large absolute cutoff $a\ge a_0$ to be specified.
The following estimate also applies if $G$ was formed without
any deletion and $H_J$ is subsequently computed with cutoff $a$.
Let $D$ specify the removed positions of the selected tuple and
their addresses. Let $f_D$ be the product of the original signs
at these positions. Under the joint mask and tuple choice the
function $\bone_G\phi'_J$ differs from
$\pm\bone_G\chi_\alpha f_D$ by mean squared norm at most $4A$,
averaged over the choices. Indeed squared error is twice the correlation deficit,
and multiplication by $f_D$ preserves it. The mean number of specified
positions is at most $2Bp(a)+R$, using the exponential moment
at one under uniform tuples and the density bound. Consequently
the entropy in nats satisfies
\[
\begin{gathered} H(D)\le (2Bp(a)+R)\ln(Bq)+\ln(B+1)
       \colwrap{}=O(n[p(a)+R/B]).\end{gathered}
\]
Condition on the count and list each position and its address.

Given $D$, draw a mask $Z_*$ independently of the initial mask
conditionally on $D$, with probabilities
$|\widehat{\bone_G f_D}(\beta)|^2/g$. The normalized spectral
law of the comparison function averaged over choices is that
of $\alpha+Z_*$. Its relative entropy to the uniform mask law
is at most $H(D)$, since
\[
\begin{gathered} H(\alpha+Z_*)\ge H(\alpha+Z_*\mid D,Z_*)=
 \colwrap{}H(\alpha\mid D)\ge\ln M-H(D).\end{gathered}
\]
Put $P=p(a)+R/B$. The uniform exponential moment of
$nz^2$ is at most three, by integrating
$\Pr(nz^2>t)\le2\exp(-2t)$ for $t\ge0$.
By Jensen applied to the likelihood ratio we obtain
\[
       \E z_{\alpha+Z_*}^2\le (H(D)+\ln 3)/n=O(P).
\]
We need more than the square-root estimate for the first moment.
The sign of the displacement will preserve the mean cancellation
of the unshifted masks.

\subsection{The signed displacement of the center}
For input direction $j$ let $r_{D,j}$ be the probability that
bit $j$ of $Z_*$ is one, conditional on $D$, minus the analogous
probability for the spectral law $|\widehat{\bone_G}|^2/g$.
The flip identity for squared Fourier weights gives
\[
 r_{D,j}=g^{-1}\Pr_X(X,X^j\in G,\ f_D(X)\ne f_D(X^j)).
\]
Indeed if exactly one endpoint belongs to $G$, the squared
difference is unchanged. Thus $0\le r_{D,j}\le1$. A union
bound over removed factors and the density bound $1+4/g$ give
\[
 n^{-1}\E_D\sum_j r_{D,j}^2
 \le n^{-1}\E_D\sum_j r_{D,j}
 \le 5F(a)/g^2.
\]
Write $b_{D,j}=\E[2\alpha_j-1\mid D]$. Subadditivity of
conditional entropy and the quadratic deficit of binary
entropy in nats give
$\E_D\sum_j b_{D,j}^2\le2I(\alpha;D)\le2H(D)$.
Indeed a bit of bias $b$ has entropy at most $\ln2-b^2/2$
by the second derivative. Use
$z_{\alpha+\beta}=z_\alpha+n^{-1}\sum_j(2\alpha_j-1)\beta_j$
for addition modulo two. Since the unconditional bits are fair,
the contribution of the law for $\bone_G$ is zero. Hence
\[
 g\E z_{\alpha+Z_*}
   =\frac gn\E_D\sum_j r_{D,j} b_{D,j}
   \le C_0\sqrt{F(a)P}.
\]
The comparison function has mean quadratic form with multiplier
$h$ at most $C_0\sqrt{F(a)P}+O(gP)$, since $h(z)=z+O(z^2)$.
Its mean squared norm after applying the multiplier is $O(gP)$
because $h(z)^2=O(z^2)$. Expand the same quadratic form for
$\bone_G\phi'_J$ by adding its error from the comparison function.
The pure error costs at most $4\cdot10^{-4} A$ and the cross
term costs $O(\sqrt{AgP})\le 10^{-3}A+O(gP)$ by
Cauchy--Schwarz and Young's inequality. Thus
\begin{equation}\label{eq:mediumselect}
 \E_\sigma H_J\le C_3\big(\sqrt{F(a)P}+gP\big)+0.002 A,
\end{equation}
where $C_3$ is independent of the cutoff.

\subsection{Changing the law of a tuple}
Let $w'_i=w_i\bone_{\{w_i\le a\}}$. Changing the address at
position $i$ from $j$ to $j'$ changes $H_J$ by at most
\[
               C_1(w'_i(j)+w'_i(j'))/B .
\]
Indeed the multiplier $z_\alpha$ is half the operator that
flips one uniformly random input coordinate. Its $m$th power
therefore gives $2^{-m}$ times the correlation after $m$
independent flips. The product of endpoint signs changes
only if the ratio of the two local signs changes along the walk.
Each step starts uniformly, so the union bound gives probability
at most $m(w'_i(j)+w'_i(j'))/B$. The indicators of $G$ are fixed.
Sum over the finitely many polynomial coefficients.

Reveal the independent uniform addresses successively. The
martingale differences of the conditional mean of $H_J$ have
absolute size $O(a/B)$ and conditional variances at most
$C_2\E[(w'_i)^2]/B^2$ by comparison with an independent
replacement. For $0<s\le c_0 B/a$ with $c_0$ sufficiently
small, applying $\exp(x)\le1+x+x^2$ for $|x|\le1$ to each
difference and iterating gives
\[
 \ln\E\exp\big(s(\E H_J-H_J)\big)\le C_2 s^2 ac/B.
\]
Here $\sum_i\E[(w'_i)^2]\le aBc/2$. Use the density bound for $\sigma$, Jensen and optimization in
$s$, truncated at $c_0 B/a$. This yields
\begin{equation}\label{eq:mediumchange}
 \E H_J\le \E_\sigma H_J+
 O\big(\sqrt{acR/B}+aR/B\big).
\end{equation}
For each fixed $a$ the error is $O_a(\tau+\Delta)$, since
$c\le u+\Delta$, $uR=O(1)$ and $R/B=O(\tau)$.

\notehead{Choice of the cutoff.}
As $p(a)\le F(a)/a$, Young's inequality gives
\[
\begin{gathered} C_3\big(\sqrt{F(a)P}+gP\big)
 \colwrap{}\le C_3 F(a)(a^{-1/2}+a^{-1})+F(a)/8+O(R/B).\end{gathered}
\]
Fix $a\ge a_0$ large enough that the first term is at most
$F(a)/8$. With this absolute choice the comparison reads
\[
 \E H_J\le F(a)/4+0.002 A+O(\tau+\Delta).
\]

\subsection{Restoring the original cost identity}
The cost identity~\eqref{eq:newcost} for the modified vectors
gives $c/2-F(a)\ge 1/2-\E_{\nu'} z_\alpha$. Hence
\eqref{eq:mediumcenter} and the preceding estimate imply
\[
 c/2\ge u/2+3F(a)/4+A/20-O(\tau+\Delta).
\]
Together with $c\le u+\Delta$ this gives $F(a)=O(\tau+\Delta)$.
It was important here to use the signed mean of the displacement.
An estimate of order $\sqrt{p(a)}$ alone would not have allowed
absorption of the cost of the removed slots at a fixed cutoff.

Finally form $T,G,m',A$ from the original record, so $m'=m$.
Apply~\eqref{eq:mediumcenter} without deletion. The uniform
mean of $H_J$ changes by $O(F(a))$ upon deleting the slots
of weight above $a$ while keeping $G$ fixed. This follows by
replacing these signs one bank at a time by constants and using
the same random-walk bound. Apply~\eqref{eq:mediumselect}
and~\eqref{eq:mediumchange} to the truncated products with
this original $G$, reselecting tuples by the original products. The original mean of $H_J$ is therefore at
most $0.002 A+O(\tau+\Delta)$. Substitution in
\eqref{eq:mediumcenter} and the original cost identity retains
$\Pi/n$ and gives the lemma, since $1/16-b-0.002>1/32$
and $m\le e+2\eta$.
\hfill$\square$

\subsection{The fixed-target conclusion}
We return to the sets and $\eta=n^{-3}$ of Section~\ref{sec:newmetric} to finish Theorem~\ref{thm:scale}. For $k<2\log_2 B$,
$k b_{B,k}=o(1)$ uniformly. For $k\ge2\log_2 B$ use
Lemma~\ref{lem:medium}, for which $k\tau_B=o(1)$.
Both lower bounds average over seeds at their own gains, giving
$u-o(1/k)\le P_{B,k}(u)\le u$. For a fixed map with $c\le u+1$,
both estimates and~\eqref{eq:newcost} imply, for a constant $C_*>0$,
\[
 c/2+C_*(c-u)_+\ge u/2+(e-m)/32+\Pi/n-o(1/k).
\]
Set $A=e-m+3n^{-3}$ and $a_u=\min(e/2,e\ln(1/e)/4)>0$.
Lemma~\ref{lem:newneigh} gives $s-t\le A$, $t\ge e-A$ and
$A\ge n^{-3}$. If $nA\ge a_u B$, the displayed inequality
forces $c\ge u+\Omega_u(1/k)$. Otherwise $t\ge e/2$ and
$\ln(1/s)\ge\frac12\ln(1/e)$ eventually. Hence
\[
 (K+2)\Pi\ge K^2 e\ln(1/e)/4-2a_u B=\Omega_u(B^2)
\]
by~\eqref{eq:newboundary}. This gives the same conclusion.
For $c>u+1$ the claim is immediate. The construction in
Section~\ref{sec:newupper} and the affine result of
Theorem~\ref{thm:affscale} complete the proof.\hfill$\square$

\section{Recovering the scale of a small loss}\label{sec:newloss}
The error in~\eqref{eq:newbroad} can exceed the effect of an
exceptional set of probability $1/B$. We next replace the broad
spectral estimate by a comparison on its complement.
Assume $u\ge u_0>1/2$, $k\ge\log_2 B$ and $\ln k=o(\sqrt B)$.
For the lower estimates here we permit $e=0$. Keep $T,t,S,s$
from Section~\ref{sec:newmetric}. Put
\[
 G=T^c,\quad g=1-t,\quad
 \epsilon=\eta+B/q,\quad A=e-m+3\epsilon .
\]
Then $g\ge u_0-\eta$, $A\ge\epsilon$, $s-t\le A$, $t\ge e-A$,
and $n\epsilon=B^2k/q+o(1)$. We retain this last term explicitly.

\begin{lemma}[A contraction on the complement]\label{lem:newcontract}
There is a matrix $J$ of operator norm at most one such that,
for $p_x=\bone_G(x)J^\top h_x$, $r_x=v_x-p_x$,
\[
\begin{gathered} \E\|p_X\|^2\ge g-O_{u_0}(A),\quad
 \E\|r_X\|^2\le t+O_{u_0}(A),\colspace{}
 \|\widehat p_a\|^2\le g/M\quad\text{for every }a .\end{gathered}
\]
\end{lemma}
\begin{proof}
Let $H$ denote the tuples using a real slot in every bank and
$g_H(x)$ their contribution to $\gamma_x$. As in
Lemma~\ref{lem:medium}, $\sum_{j\in H}|L_{aj}|\le1$ for each
mask, hence $g_H(x)\le1$. Write
$\delta=\E_G(1-g_H)$ and $\kappa=g-1/2$. Eventually $\kappa\ge(u_0-1/2)/2>0$.

For a fixed full tuple $j$, at most one mask $a$ satisfies
$|\E_G\chi_a\phi_j|>1/2$. Indeed for two distinct masks, choose
the signs yielding both absolute values. The resulting characters
agree on exactly half the cube, so the sum of the absolute
values is at most one. Call pairs above this threshold good.
The missing absolute row mass plus the mass on all other full
pairs, divided by $M$, is at most $\delta/\kappa$.
To see this, expand $\delta$ as the sum of the missing row mass
times $g$ and the average of
$|L_{aj}|(g-\operatorname{sgn}(L_{aj})\E_G\chi_a\phi_j)$.
Each term is nonnegative.

There are at most $M$ good pairs. Their squared coefficients
therefore sum to at least $M(1-\delta/\kappa)_+^2$ by
Cauchy--Schwarz. The remaining squared mass is at most
$2M\delta/\kappa$. A fraction at most $B/q$ of the columns
are outside $H$. Orthogonality of the $h_x$ gives
$\E\|L_{H^c}^{\top}h_X\|^2=\|L_{H^c}\|_{\rm F}^2/M$
for the submatrix of those columns. Consequently
\[
\begin{gathered} \delta\le e-t+\eta+\sqrt{2\delta B/(\kappa q)}
 \colwrap{}\le e-t+\eta+\delta/2+B/(\kappa q)=\delta/2+O_{u_0}(A).\end{gathered}
\]
Here we used $\E\gamma_X\ge u$, $|\E_T\gamma_X|\le\eta$,
$t\ge m-\eta$ and $A\ge\epsilon$. Thus $\delta=O_{u_0}(A)$.
Using only the total squared norm of $L$ would have given a
larger error of order $\sqrt{B/q}$.

Write $s_j=\sum_a|L_{aj}|$. Each column has at most one good coefficient and it has magnitude at most one. Therefore $M^{-1}\sum_{j\in H}(s_j-1)_+
\le\delta/(g-1/2)$. Set $J_{aj}=L_{aj}/\max(1,s_j)$ on full
columns and zero elsewhere. Absolute row and column sums are
at most one, so $\|J\|_{\rm op}\le1$ by Cauchy--Schwarz on each
row and summation. The change on full columns costs at most the
displayed excess in mean inner product. Thus
$\E\langle p_X,v_X\rangle\ge g-O_{u_0}(A)$.
Use $\E\|p_X\|^2\le g$ and
$2\langle p_x,v_x\rangle\le\|p_x\|^2+1$ on $G$ to obtain the
first two estimates. Finally
$\|\E_G\chi_a(X)h_X\|^2=g/M$ by orthogonality of the columns
$h_x$. Applying $J^\top$ proves the last estimate.
\end{proof}

\notehead{The role of the normalization.}
The estimate $\|\widehat p_a\|^2\le g/M$ uses the same $g$ that
appears in $\E\|p_X\|^2$. Replacing the contraction by a matrix
with a bounded but larger norm would lose this cancellation.
For $g\le1/2$ two different characters can agree everywhere on
$G$, so the clipping argument gives no corresponding guarantee.

\subsection{Centering the Fourier weights}
We claim that for all sufficiently large $B$,
\begin{equation}\label{eq:newcenter}
 \E_\nu |a|\ge nu/2+n A/32-O_{u_0}(1+n\epsilon).
\end{equation}
All implicit constants in the proof may depend on $u_0$.
By Lemma~\ref{lem:newcontract},
$\sum_{E_0}\|\widehat p_a\|^2\le g|E_0|/M$ is exponentially
small. On $E_0$ the squared mass of $\widehat r$ is at least
$m-\eta$, by the reverse triangle inequality and the exponential
bound. Therefore for some constant $C_1\ge1$,
\[
 \sum_{a\notin E_0}\|\widehat r_a\|^2
 \le t-m+O(A)+\eta\le C_1 A.
\]
Fix $0<b<1/8$ so small that $b C_1\le1/64$. Take
$H_1=\{a:\Gamma(a)\le bn\}$. On its complement
$\nu(H_1^c)\le e+\eta$ by~\eqref{eq:newtail} with the choice
in Section~\ref{sec:newspectrum}. Since
$\Gamma\le7n/16$ off $E_0$ and $E_0\subset H_1^c$,
\[
\begin{gathered} \sum_{a\notin H_1}\Gamma(a)\nu_a
 \le nm/2+(7n/16)(e+\eta-m)
 \colwrap{}\le ne/2-nA/16+O(n\epsilon).\end{gathered}
\]

On $H_1$ expand the squared norm of $\widehat p_a+\widehat r_a$.
The pure residual term contributes at most $bn C_1 A$.
The absolute cross term costs $O(\sqrt{n A})$, since
$\sum_a\Gamma(a)^2\|\widehat p_a\|^2\le gn/4$ by the uniform
binomial variance. To bound the pure $p$ term set
$\Delta_a=g/M-\|\widehat p_a\|^2$. These numbers are nonnegative
and sum to $O(A)$. The uniform sum of $\Gamma$ on $H_1$ is
nonpositive, since all deleted values are positive and the whole
sum vanishes. Hence
\[
\begin{gathered} \sum_{a\in H_1}\Gamma(a)\|\widehat p_a\|^2
 \le\sum_a|\Gamma(a)|\Delta_a
 \colwrap{}\le\sqrt{(gn/4)\sum_a\Delta_a}=O(\sqrt{n A}).\end{gathered}
\]
Together these inequalities bound $\E_\nu\Gamma$ by
$ne/2-3nA/64+O(\sqrt{n A})+O(n\epsilon)$.
Absorbing the square root by $nA/64+O(1)$ and using
$n\epsilon=B^2k/q+o(1)$ proves~\eqref{eq:newcenter}.

\subsection{A matching entropy price}
\noindent\emph{Proof of Theorem~\ref{thm:smallloss}.}
The growth conditions imply $BH_e\to\infty$, $Bk/q=o(H_e)$,
and eventually $k\ge\log_2 B$. Since $x\ln(1/x)$ increases
near zero, $BH_e\to\infty$ implies $e>B^{-1-\xi}$ eventually
for each $\xi>0$. In particular $\eta=o(e)$ and
$\ln(1/e)\le(1+o(1))\ln B$.
If $nA\ge B H_e/2$,~\eqref{eq:newcenter} and~\eqref{eq:newcost} give
\[
\begin{gathered} nc/2\ge nu/2+B H_e/64-O_{u_0}(1+n\epsilon)
       \colwrap{}=nu/2+B H_e/64-o(BH_e).\end{gathered}
\]
Otherwise $A<H_e/(2k)\le(\ln 2+o(1))e/2$, hence $t\ge e/2$.
Since $s\le e+\eta$, we have
$\ln(1/s)\ge\frac12\ln(1/e)$ for large $B$.
By~\eqref{eq:newboundary},
$(K+2)\Pi\ge K^2 H_e/4-BH_e$.
As $K=2^{-18}B$ this gives $\Pi=\Omega(B H_e)$.
Substitution in~\eqref{eq:newcenter} and~\eqref{eq:newcost}
proves the fixed lower bound. Section~\ref{sec:newupper}
gives the matching construction.

For public mixtures apply~\eqref{eq:newcenter} with cutoff $3/4$
at the actual gain of each branch of gain at least $3/4$, including
perfect branches. Their costs fall short of their gains by at most
$O(1/n+B/q)$. Other branches have total probability at most $4e$.
For these use Lemma~\ref{lem:medium} if $k\ge2\log_2 B$, and
\eqref{eq:newbroad} otherwise. Thus
\[
\begin{gathered} 0\le u-P_{B,k}(u)\le O(1/n+B/q+e\,r_{B,k}),\colspace{}
 r_{B,k}=
 \begin{cases}
 B^{-1/2}&k\ge2\log_2 B,\\
 b_{B,k}&k<2\log_2 B .
 \end{cases}\end{gathered}
\]
The first two errors are $o(H_e/k)$. In the lower range $k b_{B,k}=o(1)$.
In the upper range the extra hypothesis $k/\sqrt B\le K_0\ln(1/e)$
makes the last error $O_{K_0}(H_e/k)$. The direct lottery always
gives the other direction, proving the theorem.\hfill$\square$

\begin{corollary}[Updating from the previous record]\label{cor:newold}
Theorems~\ref{thm:scale} and~\ref{thm:smallloss} retain their
bounds if each map must be maintainable from its own record,
the flip index and the fixed public choice.
\end{corollary}
\begin{proof}
The converses allowed all maps. The upper construction is
injective, so one may invert, flip and rebuild. The direct and
constant maps are also maintainable. This argument includes no
bound on the instructions or old probes required for inversion.
\end{proof}

\subsection{A limitation for long words at half gain}
\begin{proposition}[When a fixed record beats the direct lottery]\label{prop:longword}
For each fixed $0<u<1/2$, as $B\to\infty$ with $B=o(k)$,
\[
                 D_{B,k}(u)\le u-\Omega_u(1/B).
\]
At $u=1/2$, if $B\log B=o(k)$, then
$D_{B,k}(1/2)\le 1/2-\Omega(1/(B\log B))$.
Both constructions are injective.
\end{proposition}
\begin{proof}
Use the initial interval gate of Section~\ref{sec:newupper}.
In the first bank omit $\lfloor \delta q\rfloor$ masks containing
the most significant bit and having weight at least $k/2$.
There are at least $q/4$ such masks by binomial symmetry.
Set their slots to zero and read each requested omitted mask
with that bit removed. For large $k$ all singleton slots survive.
Write $p$ for the active probability. The normalized cost now obeys
\[
 c\le p+2/q+4/k-p\lfloor\delta q\rfloor/(Bq).
\]
Indeed at fixed initial activity each omitted mask saves at least
$k/2$ changes summed over all directions on every active input.
The earlier upper charge for crossing the gate still applies.

For $u<1/2$ take $\delta=1/4$ and the same rounded $p$ as
in Section~\ref{sec:newupper}. Eventually $p\le1/2$, so the
omitted bit is zero on every active input. The original certification
event still gives an exact answer and $p-u=o(1/B)$.

At $u=1/2$ set $a=2^{-\lceil3\log_2 B\rceil}$,
$p=1/2+a$ and $\delta=1/(32\log_2 B)$. This $p$ is representable
for large $B$. Use the prior when certification fails. When it
succeeds, for each omitted local mask assign predictive probability
$1-a/p$ to the computed sign and $a/p$ to its opposite.
For any fixed question the certification test on the later words
is independent of the first word conditional on activity. Hence
the error rate conditional on certification for an omitted mask
is exactly $a/p$ whenever certification has positive probability. Such questions have fraction at most $2\delta$.
With the binary entropy bound $h_2(z)\le z\log_2(\exp(1)/z)$,
\[
 U\ge p(1-(7/8)^{B-1})-2\delta p\, h_2(a/p)>1/2
\]
eventually, since $2\delta\log_2(\exp(1)p/a)<1/2$ then.
The saving in the cost bound dominates $a+2/q+4/k$.

\end{proof}

\subsection{An explicit saving at linear word length}
\begin{proposition}[A gate controlled by one bit]\label{prop:half}
For $B\ge16$, $k\ge4B-2$ and $0<u<1$,
\[
 u-P_{B,k}(u)>\min(u,1-u)\frac{k-4B+3}{8Bk}.
\]
In particular if $k\ge(4+\xi)B$ with fixed $\xi>0$, the
saving is at least of order $\min(u,1-u)/B$.
\end{proposition}
\begin{proof}
Activate exactly when the first bit is zero. Retain all
singletons and omit all nonsingleton masks containing the first
bit in the first bank. All other nonsingleton slots are their
local parities on active inputs and zero otherwise. In reading,
remove the first bit from the requested mask. On certification
by a later bank this alteration preserves the answer, giving gain
at least $v=(1-\theta^{B-1})/2$ with $\theta$ from
Section~\ref{sec:newupper}.

A retained nonsingleton of weight $d$ changes on each of its
$d$ input directions with probability $1/2$ and on the control
direction with probability $1/2$. All other flips leave it
unchanged. On $l$ free bits the sum of $d+1$ over nonsingletons
is $(l+2)2^{l-1}-2l-1$ by the binomial identity. Use $l=k-1$
in the first bank and $l=k$ in the others. The singleton slots
add one change per flip, so
\[
 c=\frac12-\frac{k-4B+3}{4Bk}+\frac{2-B}{qBk}.
\]
Here $\theta\le9/16$ and $(9/16)^{B-1}/2<1/(32B^2)$.
The last inequality holds at $16$ and $B^2(9/16)^{B-1}$
decreases thereafter. Since $(k-4B+3)/(8Bk)>1/(32B^2)$,
we have $v-c>(k-4B+3)/(8Bk)$.
For $u\le v$ mix this record with a constant record with
weight $u/v$ on the former. For $u>v$ mix with complete tables
with weight $(1-u)/(1-v)$ on the gated record. Either weight
is at least $\min(u,1-u)$. All records are maintainable from
their own contents and the flip index.
\end{proof}

\section{Affine storage at variable gain}\label{sec:newaff}
\subsection{How small a gain can force the full affine cost?}
For an affine record, each slot has a label in $\F^n$, the coefficient
vector of its affine form. It may involve every input coordinate.
There is a threshold even when the gain target tends to zero.

\begin{theorem}[A threshold for fixed affine records]\label{thm:affscale}
Take $n=Bk$, $q=2^k$, $M=2^n$ in the balanced parity model.
Let $R$ be the infimum of $2C/q$ over fixed affine records of gain
at least $u$. For every sequence $B\to\infty$, $k\ge1$ and
$0<u\le1$,
\[
                   R\longrightarrow 1
       \quad\Longleftrightarrow\quad \ln(1/u)=o(B).
\]
With $z=(1+\ln(1/u))/B\to0$, the estimate is
\[
 0\le 1-R=O\left(\big[z(1+\ln(1/z)/k)\big]^{1/4}\right).
\]
With public mixtures of affine records, the corresponding normalized
infimum lies in $[u-1/(2\sqrt n),u]$.
\end{theorem}
\begin{proof}
Independently select an option in each bank, uniformly among its
$q-1$ slots and a skip with label zero. Write $V_i$ for the selected
label, $S=\bigoplus_i V_i$ and $T=\sum_i |V_i|$. Then $2C/q=2\E T/n$.
At a reachable leaf the input is uniform on the affine fiber of
the observed equations, since reproducing their answers also
reproduces the path. A parity outside their span is fair on this
fiber. Conversely any represented sum can be read exactly.
Thus $s=|\supp S|/M$ satisfies $s\ge U$, since even the optimal
gain on nonempty questions is $(Ms-1)/(M-1)$.

Choose one tuple per represented mask. Let $A$ be the event that
the tuple is chosen. Then $\Pr(A)=s$ and $S$ given $A$ is uniform
on its support. Couple to a uniform mask of weight $W$ by filling
the complement of $A$ with the missing masks uniformly. On $A$,
$T\ge W$. Consequently
\[
 \frac{2\E T}{n}\ge \frac{2\E[\bone_A W]}n
 \ge s-\sqrt{s(1-s)/n},
\]
by the binomial variance. Average over a public choice for the
stated mixture bound. Direct tables, used always or with probability
$u$ and constant records otherwise, give the upper bounds.

For the fixed record suppose $\E T\le n/2$ and $s\ge u$.
We will use the following estimate for a sum $Y$ of independent
variables in $[0,1]$. For $0<h\le1$,
\[
 \E[Y\mid A]\le (1+h)\E Y + h^{-1}\ln(1/u).
\]
Indeed Jensen's inequality bounds $h\E[Y\mid A]$ by
$\ln(1/s)+\ln\E\exp(hY)$. The second term is at most
$(\exp(h)-1)\E Y$ by the chord of the exponential on $[0,h]$,
independence and $\ln(1+x)\le x$. Use $\exp(h)-1\le h+h^2$.

Set $t=k\lambda$ and call a label heavy if its weight exceeds $t$.
The expected number of heavy labels before conditioning is at most
$n/(2t)$. Given $A$ it is at most $Bp$, with $p=1/\lambda+z$,
by the preceding estimate at $h=1$. Choose $\lambda$ with $p\le1/2$.
Let $D$ list the heavy positions and their option indices. By
subadditivity and concavity of binary entropy,
\[
 H(D\mid A)\le B h_2(p)+kBp,\qquad
 V=S\oplus\bigoplus_{i\ {\rm heavy}} V_i .
\]
Then $H(V\mid A)\ge n-d$ for
$d=\log_2(1/u)+B h_2(p)+kBp$, since $V,D$ determine $S$.
Here conditioning on $A$ means conditioning on the event itself.
For a bit of mean $a$, $1-h_2(a)\ge2(a-1/2)^2/\ln2$ by curvature.
Apply this coordinatewise, use subadditivity and Cauchy--Schwarz,
and obtain $\E[|V|\mid A]\ge n/2-\sqrt{nd\ln2/2}$.

The light weight $Z=\sum_i |V_i|\bone_{\{|V_i|\le t\}}$ dominates
$|V|$. Applying the exponential estimate to $Z/t$ yields
\[
 \frac{2C}q\ge 1-\sqrt{2d\ln2/n}-h-2\lambda z/h,
\]
since $\E Z\le\E T\le n/2$. Take
$\lambda=\sqrt{(1+\ln(1/z)/k)/z}$ and $h=\sqrt{\lambda z}$.
As $z\to0$, $\lambda\to\infty$, $h\to0$ and eventually
$p\le2/\lambda\le1/2$. Use $h_2(p)\le p\log_2(\exp(1)/p)$
to obtain the asserted rate.

Conversely, suppose $\ln(1/u)\ge aB$ along a subsequence for
some $a>0$. Fix $0<c<\min(1,a/\ln2)$ and let $m=\lfloor cB\rfloor$.
In $m$ direct tables set to zero all slots whose masks use the
first bit of that word. Retain all other slots. Exactly $M2^{-m}$
masks remain readable including zero. The gain
$(M2^{-m}-1)/(M-1)$ exceeds $u$ eventually, whereas
\[
           \frac{2C}q
        =1-\frac mB\left(1-\frac{k-1}{2k}\right)
        \le1-\frac{m}{2B}.
\]
This rules out convergence to one and proves the converse.
\end{proof}

\subsection{An exact affine law uniform in the word size}
The additive error for public affine records can be removed.
The following sufficient range includes $B=256$.
\begin{theorem}[All gains and all word sizes]\label{thm:affuniform}
For every $B\ge256$, $k\ge1$ and $0\le u\le1$,
\[
            \inf_{\text{public affine},\ U\ge u}C=(q/2)u .
\]
Equality for the affine optimum requires full-gain affine records of cost $q/2$ with
probability $u$ and constant records otherwise.
\end{theorem}
\begin{proof}
Use the tuple and coupling of Theorem~\ref{thm:affscale}.
Write $F=A^c$, $\epsilon=1-s$ and $L=\log_2 B$.
It suffices to show $2\E T/n\ge s$ for a nonconstant record.
Suppose $\E T<n/2$. Some input coordinate then occurs in the
selected labels with expected multiplicity below $1/2$, hence
at most $1/2-1/q$ by integrality. Its bit in $S$ is one with
probability at most that large. By the coupling $\epsilon\ge1/q$.
A nonconstant record gives $2\E T/n\ge 2/(nq)$, so assume
$s>2/(nq)$.

Call a label light when its weight is below $d=k/(2L)$ and put
$r=q^{-1}\sum_{j<d}\binom nj$. We use
\[
                r\le q^{-1/8},\qquad r\le 1/16\quad(k\ge4).
\]
For $d\le1$ this follows from $r=1/q$. Otherwise substitute
$x=d/n$ in $(1+x)^n$ to bound the count by
$(\exp(1)n/d)^d\le q^{7/8}$, using
$2\exp(1)L\le 2^{3L/4}$ for $L\ge8$.
This gives both bounds when $k\ge32$. If $d>1$ and $k<32$,
then $17\le k<32$ and $d<2$. Thus
$r=(1+kB)/q\le(k+1)2^{-k/2}<1/16$.

For bank $i$ set $a_i=|\supp V_i|/q$ and let $p_i$ be its
probability of a light label. The number $N$ of light selections
is a sum of independent indicators. By counting distinct labels,
\[
\begin{gathered} s\le\prod_i a_i,\qquad p_i\le1-a_i+r,\colspace{}
 \E N\le Br+\ln(1/s),\qquad T\ge d(B-N).\end{gathered}
\]
For $s<\exp(-B/32)$, the arithmetic and geometric means give
\[
 \frac{2\E T}n\ge\frac{s^{1/B}-r}{L}
 \ge\frac{s^{1/B}}{32L}>s .
\]
Indeed $s^{1/B}\ge q^{-1/16}$ since
$\log_2(nq/2)\le L+2k\le kB/16$, and
$q^{-1/16}\le2^{-1/16}<31/32$. Also $32L<\exp((B-1)/32)$
at $B=256$ and the right side grows faster thereafter.

Now suppose $s\ge\exp(-B/32)$. For any sum $Z$ of $m$ independent
indicators, regardless of dependence on $F$,
\[
 \E[Z\mid F]\le \E Z+\sqrt{m\ln(1/\epsilon)/2}.
\]
Indeed, the log moment generating function of a centered indicator
has second derivative at most $1/4$, the variance under an exponential
tilt. Sum the bounds $t^2/8$, apply Jensen on $F$ and minimize
$m t/8+\ln(1/\epsilon)/t$ over $t>0$.

We claim $\E[T\mid F]\ge 5Bd/8$. When $\epsilon\ge\exp(-B/8)$,
the conditional estimate gives
$\E[N\mid F]\le B(r+1/32+1/4)$. For $k\ge4$ this is at most
$11B/32$. For $k\le3$, use $r\le1/2$, $d\le3/16$ and the
stronger $T\ge B-N$ since each nonlight label weighs at least one.
Then $\E[T\mid F]\ge7B/32\ge5Bd/8$.

When $\epsilon<\exp(-B/8)$, each $a_i\ge s$ and
$p_i\le\epsilon+q^{-1/8}\le(17/16)\epsilon^{1/8}$.
A union bound over subsets and independence before conditioning
give
\[
\begin{gathered} \Pr(N\ge B/3)\le 2^B((17/16)\epsilon^{1/8})^{B/3}
 \colwrap{}\le \epsilon\exp\!\left[B\left(\tfrac34-
                       \tfrac{B-24}{192}\right)\right]
 <\epsilon/16 .\end{gathered}
\]
Hence $T\ge2Bd/3$ on at least $15/16$ of $F$, proving the claim.

Apply the conditional moment bound to the binomial $W$.
Since $\epsilon\ge1/q$ and $\sqrt B/L$ increases for $B\ge256$,
\[
 \E[W-n/2\mid F]\le n\sqrt{\frac{\ln2}{2B}}
          <\frac{5n}{16L}=\frac{5Bd}{8}\le\E[T\mid F].
\]
Together with $T\ge W$ on $A$ this proves $\E T\ge sn/2$.
A nonconstant record with $s<1$ has $U<s$, so the cost
inequality is strict relative to its gain. At $s=1$, equality
requires full gain and cost $q/2$. Average over the public seed
and use the direct and constant mixture for attainment.

\end{proof}

\subsection{The exact threshold for improving on direct mixing}
\begin{proposition}[One input bit per bank]\label{prop:onebit}
For every $B,k\ge1$ and $0<u<1$, $P_{B,k}(u)<u$ if and only
if $k\ge2$. At $u=0,1$ the direct mixture is optimal.
\end{proposition}
\begin{proof}
Suppose $k=1$. For any fixed map let $L$ be the number of
distinct records. The centered functions of the record have
dimension $L-1$, so Proposition~\ref{prop:spec} gives
$U\le(L-1)/(M-1)$. If a fiber has size $a$, concavity on $[1,M]$
bounds $a\log_2(M/a)$ below by the chord $n(M-a)/(M-1)$.
Sum over fibers and divide by $M$ to get $H(R)\ge n(L-1)/(M-1)$.
Apply the entropy tensorization of Section~\ref{sec:newmetric}
in bits to each fiber indicator, then sum. A pair of inputs
differing in one coordinate contributes zero if their records
agree, and two terms of $1/2$ bit otherwise. Hence
\[
 nU\le H(R)\le\sum_j\Pr\{R(X)\ne R(X^j)\}\le n C .
\]
Averaging proves $P_{B,1}(u)\ge u$, since $q/2=1$.

For $k\ge2$ store only $\bone_{\{X=0\}}$, in one slot.
For each nonzero mask the posterior sign mean is one on a hit
and $-1/(M-1)$ on a miss. This gives
\[
\begin{gathered} v=1/M+(1-1/M)\psi(1/(M-1))>1/M,\colspace{}
 C=2/M<(q/2)v .\end{gathered}
\]
The strict gain on misses is essential at $k=2$. Mixing with
the constant or complete record gives the claimed improvement
at every interior target. At zero gain cost zero suffices.
At full gain almost every seed must be perfect, so
Theorem~\ref{thm:bank} gives the opposite endpoint.
\end{proof}

\section{Changing the answer channel and the input law}
\label{sec:chantransport}
The fixed-record proof has a useful feature. After converting the
initial prediction condition, it only needs a mean of squared posterior
signs. This permits a change in the question law, the input law and
the channel producing the answer.

Write $M=2^n$, $N=M-1$ and $S=\chi_A(X)$, with $A$ a nonzero mask.
Here we relax the independence in Section~\ref{sec:model}. Use any joint law of $(X,A)$ and write $w_a=\Pr(A=a)$.
Conditional on $A=a$, suppose that the answer $Y$ comes from $S$
through a fixed channel with a finite output alphabet. Write $I_a(p)$
for its mutual information in bits at $\Pr(S=1)=p$. Define
\[
\begin{gathered} d_a=\inf_{0<p<1}\frac{I_a(p)}{4p(1-p)},\colspace{}
 D=\sum_a w_a d_a,\qquad J=I(X;Y\mid A).\end{gathered}
\]
Assume $D,J>0$ and write $\lambda_a=w_a d_a/D$.
By concavity of output entropy, $I_a$ is concave in $p$ and vanishes
at both endpoints. Its chords to the midpoint show that
$I_a(p)\ge 2\min(p,1-p)I_a(1/2)$. In particular
$I_a(1/2)/2\le d_a\le I_a(1/2)$.

\begin{theorem}[Change of law for the update comparison]\label{thm:chantransport}
Suppose that in the uniform input and uniform nonzero mask experiment
every fixed record and family of legal trees with
\[
 \frac1N\sum_{a\ne0}\E_0\big[\E_0(\chi_a(X)\mid V_a)^2\big]
 \ge1-\varepsilon
\]
has uniform flip cost greater than $L$. The subscript $0$ denotes
uniform input, and $V_a$ is the transcript for mask $a$. Assume
that the new question and update laws satisfy
\[
\begin{gathered} \lambda_a\Pr(X=x\mid A=a)\ge\frac{\beta}{MN},
 \colspace{} \Pr_{\rm upd}(X=x,F=j)\ge\frac{\zeta}{Mn}\end{gathered}
\]
for all $x,a,j$, with $\beta,\zeta>0$, where $F$ is the flipped
coordinate. Then any fixed record achieving logarithmic gain $u$
or more, with $J-u\le\varepsilon\beta D$, costs more than
$\zeta L$ on average. In balanced banks with $n=Bk$, $q=2^k$,
a public mixture achieves any $0\le u\le J$ at cost $qu/(2J)$.
\end{theorem}
\begin{proof}
Fix trees with optimal posterior predictions. Since output depends on
the input through the sign, the residual information is
\[
\begin{gathered} J-I(Y;V_A\mid A)=\sum_a w_a\E[I_a(p_a)\mid A=a],
 \colspace{} p_a=\Pr(S=1\mid A=a,V_a).\end{gathered}
\]
This bounds $J-u$ below by
$D\sum_a\lambda_a\E[4p_a(1-p_a)\mid A=a]$.
The sum is the minimum mean squared error for predicting $S$ from
$(A,V_A)$ under the law with mask probabilities $\lambda_a$ and
unchanged conditional inputs. For each predictor its nonnegative
squared loss has expectation at least $\beta$ times its uniform
expectation. Taking minima preserves that inequality. The uniform
minimum is one minus the mean squared posterior sign in the
hypothesis. Thus those same trees, with posterior signs recalculated
under the uniform law, meet its threshold. The second density bound
transfers the cost because each flip costs a nonnegative number of
changes. Finally direct tables read $S$ exactly at cost $q/2$ on
every flip, so they give all $J$ bits. Select them with probability
$u/J$ and otherwise use the constant record.
\end{proof}

For a binary sign answer with conditional mean $\eta_a S$, the
formula is especially simple. We have
$I_a(p)=\psi(\eta_a)-\psi((2p-1)\eta_a)$.
Since $\psi(tz)\le t^2\psi(z)$ for $|t|,|z|\le1$,
$d_a=\psi(\eta_a)$ by taking $p=1/2$ for equality.
With uniform input and masks and a common nonzero reliability
$|\eta_a|=\eta$, we have $D=J=\psi(\eta)$ and $\beta=1$.
A relative gain of $0.99$ therefore forces mean squared posterior sign at least $0.99$. The absolute target is $0.99\psi(\eta)$ bits and tends to zero with $\eta$.
At $\eta=0$ a constant record suffices.

\begin{corollary}[Uniform transfer over answer noise]\label{cor:uniformnoise}
Let $X,A$ and the update law be uniform as in the balanced bank
experiment. On each question use the same binary-input channel
with finite output alphabet, whose two output laws are exchanged
by a permutation of order two. Let $J>0$ be its information at
a fair input. In Theorems~\ref{thm:scale} and~\ref{thm:smallloss}
replace the absolute target $u$ by $uJ$, keeping $u$ and $e=1-u$
in the displayed cost estimates. The estimates hold uniformly
over these channels, even if $J$ tends to zero.
\end{corollary}
\begin{proof}
Write $P_+,P_-$ for the two laws, $m=(P_++P_-)/2$ and
$r=(P_+-P_-)/(2m)$ on the support of $m$. Under $m$, $r$ has a
symmetric law. Thus
\[
 J=\E_m\psi(r),\qquad
 I_a(p)=J-\E_m\psi((2p-1)r).
\]
Indeed the mean relative entropy of the two laws to $m$ at
either mixing weight equals $J$ by symmetry. Subtract the relative
entropy of their mixture to $m$ and pair opposite values of $r$.
Since $\psi(tz)\le t^2\psi(z)$ by~\eqref{eq:series}, we obtain $I_a(p)\ge4p(1-p)J$, with equality at $p=1/2$. Thus $d_a=J$. Consequently a relative gain $u$ forces
mean squared posterior sign at least $u$, the only statistical
input to the deterministic lower bounds. For the public lower
bound condition on each seed first. At any reached leaf of an
affine record the sign is either fair or known, so the normalized
affine criterion also stays unchanged.

Direct and constant records give relative gains one and zero.
In the construction of Section~\ref{sec:newupper} use the sign's
channel law on certified trials and the prior $m$ otherwise.
For either true sign, predicting its channel law saves exactly
$J$ bits in conditional expectation. Hence the certified fraction
gives the same lower bound on relative gain as before. The record
and all its update costs are unchanged.
\end{proof}

\section{Materializing the tables in words}\label{sec:packed}
We can charge address generation, packing and updates for a growing
family without a large read-only table. Keep the same statistical
experiment and the same one-bit query interface. Pack the slots in
fixed positions in words of $w=2^r$ bits, allowing constant padding.
An updater sees the previous record and the flip index. Use a serial
word RAM with unit-cost reads, writes, shifts, Boolean operations
and integer arithmetic on one word. Work registers are temporary.
The seed is available as in Section~\ref{sec:newmodel}.

\begin{proposition}[Mean word writes]\label{prop:packed}
In the model of Section~\ref{sec:newmodel}, take $B,k\to\infty$,
$w\ge k+\lceil\log_2 B\rceil+1$ and $r=o(k)$. At fixed
$0<u<1$, for either fixed or public records the minimum expected
number of word writes is
\[
                   (u+o(1))\,q/(2w).
\]
The minimum mean update time is $\Theta_u(q/w)$ operations.
The constructions take $O(Bq/w)$ operations to build.
\end{proposition}
\begin{proof}
Each word write changes at most $w$ slots. Since $b_{B,k}=o(1)$ uniformly in $k\ge1$,~\eqref{eq:pubbroad}
gives both lower bounds. For the upper bounds put masks in binary
order, with a zero at address zero. In a full table the lowest $r$
input directions change every word. The others change half of the
words. Thus an active update at fixed activity writes on average
$(1+r/k)q/(2w)$ words. For a low direction generate its repeated
bit mask in $O(w)$ operations and XOR it into every word. For a
high direction complement exactly the selected words in one scan.
This proves the public upper bounds by mixing with a constant map.

For the fixed construction of Section~\ref{sec:newupper}, recover
the first input word from its singletons in $O(k)$ operations.
A stable inactive flip writes only one singleton. For an activity
change rebuild all banks. Before overwriting each bank extract its
singletons, applying the requested flip in the affected bank.
For an active bank form the first word of parities by successively
doubling a bit string, appending a copy complemented exactly when
the next input bit is one. Continue doubling in whole words for
the remaining directions. Each new word needs one write and
constant work. For an inactive bank clear all words and restore
the $k$ singleton positions. Both builds cost $O(q/w)$ per bank
since $w+k=o(q/w)$. The gate threshold fits in one word.

A rebuild occurs with probability $I/(Bk)$, so it adds at most
$O(q/(wk))$ in expectation. For the stable active flips we can
upper bound by counting all initially active flips, of probability
$p=u+o(1)$ independent of the direction. This gives both upper
bounds using only a constant number of work registers.
\end{proof}

\section{What one finite saving would require}\label{sec:finite}
Here is a test using only the model in Section~\ref{sec:newmodel}.
Let $Q_0=q/2$ be the cost in changed bits of complete tables.
For a fixed map with optimal readers let $v$ denote its gain
and $\delta=Q_0v-C$ its saving against the direct line.
At target $0<u<1$ the public optimum can be taken at equality
by dilution with a constant map. As two maps suffice, a saving
of at least $s>0$ is attainable exactly when a single map at
$v=u$ saves at least $s$, or two maps with $v_L<u<v_H$ satisfy
\[
 \frac{\delta_L-s}{u-v_L}\ \ge\
 \frac{s-\delta_H}{v_H-u}.
\]
Indeed multiply by the two positive denominators. The result is
the condition that the linear interpolation of their savings
at $u$ is at least $s$. If the upper map is the complete table,
this reduces to $\delta_L\ge s(1-v_L)/(1-u)$.

For $B=256$, $k=16$, $u=0.99$, Theorem~\ref{thm:affuniform}
gives the exact public affine cost $32440.32$.
Proposition~\ref{prop:onebit} gives a strict improvement for
unrestricted public records. Saving a \emph{whole} bit, or
reaching $32439.32$, is a separate open question. A lower
map with $\delta_L\ge100(1-v_L)$ suffices. Necessity for
the unrestricted problem would require controlling both ends
of the displayed comparison. No asymptotic error term is
evaluated at this finite size.

\section{What can be transferred}\label{sec:conclusion}
The two directions of the resource comparison in
Section~\ref{sec:region} concern the same record. Its admissible
transcripts limit predictive value, while the input edges limit
how cheaply it can be maintained. A fixed map must pay for the
boundary of a region on which little can be predicted. An
independent public choice need not create such a boundary.

The rank bound alone loses precision around $B^{1/4}$.
Lemma~\ref{lem:medium} passes that scale. At fixed $u>1/2$,
Theorem~\ref{thm:smallloss} determines the order of $D-P$
through $k=O(\sqrt B)$. For $\sqrt B\ll k\ll B$ we still lack a
matching public converse. At $k\ge(4+\xi)B$ for fixed $\xi>0$,
Proposition~\ref{prop:half} saves at least order $1/B$ at fixed
gain. Neither endpoint is known to be a sharp transition.

Even for short words the leading constant of $k(D-u)$ is unknown.
Could a gradual loss of accuracy improve on the interval gate?
Determining $u-P$ requires controlling low-gain branches as well.
The channel comparison is one-sided for general laws. The word
model leaves cache effects and history-dependent representations
open.

\end{document}